\documentclass[longauth]{aa}
\usepackage{graphicx}
\usepackage{txfonts}
\usepackage[colorlinks=true, linkcolor=blue, citecolor=cyan, urlcolor=blue]{hyperref}
\usepackage[nameinlink]{cleveref}
\usepackage{multirow}

\providecommand{\orcit}[1]{\protect\href{https://orcid.org/#1}{\protect\includegraphics[width=8pt]{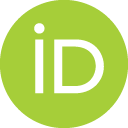}}}
\providecommand{\gaia}{{\it Gaia }}
\providecommand{\gaias}{{\it Gaia's }}

\providecommand{\masyr}{mas~yr$^{-1}$}

\newcommand\gdr[1]{\gaia~DR#1}

\makeatletter
\renewcommand*\maketitle{%
  \thispagestyle{firstpage}
\begingroup
    \if@wideboxfn
    \setlength\bibindent{1.4\parindent}
    \else
    \setlength\bibindent{\parindent}
    \fi
    \renewcommand*\thefootnote{\@fnsymbol\c@footnote}%
    \renewcommand\@makefntext[1]{%
    \ifaa@longfn\hsize\textwidth\fi
    \noindent
    \hb@xt@\bibindent{\hss\@makefnmark\enspace}##1}
  \ifaa@twocolumn
  \begin{aa@strip}
    \aa@maketitle
    \@thanks
  \end{aa@strip}
  \else
    \begingroup
      \let\thanks\footnote
      \aa@maketitle
    \endgroup
  \fi
\endgroup
  \setcounter{footnote}{0}%
}
\makeatother

\begin{document} 
    \title{\gaia Data Release 4:\\Crowded-field image analysis}
    \titlerunning{\gaia DR4: Crowded-Field Image Analysis}
    \authorrunning{Gaia Collaboration, A.~Mints, K.~Weingrill, et al.}
    
    \author{
    	A.~Mints\orcit{0000-0002-8440-1455}\inst{\ref{inst:aip}},   
    	K.~Weingrill\orcit{0000-0002-8163-2493}\inst{\ref{inst:aip}},
    	J.~Casta\~neda\orcit{0000-0001-7820-946X}\inst{\ref{inst:dapcom},\ref{inst:ub},\ref{inst:ieec}},
    	J.~Hern\'{a}ndez\orcit{0000-0002-0361-4994}\inst{\ref{inst:ESAC}},
    	F.~De~Angeli\orcit{0000-0003-1879-0488}\inst{\ref{inst:ioa}},
    	M.~Biermann\orcit{0000-0002-5791-9056}\inst{\ref{inst:ari}},    
    	S.~Bartolome\orcit{0000-0002-6290-6030}\inst{\ref{inst:dapcom},\ref{inst:ub},\ref{inst:ieec}}, 
    	U.~Bastian\orcit{0000-0002-8667-1715}\inst{\ref{inst:ari}},
    	M.~Davidson\orcit{0000-0001-9271-4411}\inst{\ref{inst:ifa}},
    	D.~W.~Evans\orcit{0000-0002-6685-5998}\inst{\ref{inst:ioa}},
    	C.~Fabricius\orcit{0000-0003-2639-1372}\inst{\ref{inst:ieec},\ref{inst:ub},\ref{inst:fqa}},
    	Z.~Kostrzewa-Rutkowska \inst{\ref{inst:leiden},\ref{inst:ATG}},
    	L.~Lindegren\orcit{0000-0002-5443-3026}\inst{\ref{inst:lo}},
    	M.~Ramos-Lerate\orcit{0009-0005-4677-8031}\inst{\ref{inst:TPZ}},
    	N.~Rowell\orcit{0000-0003-3809-1895}\inst{\ref{inst:ifa}},
    	D.~Ruz-Mieres\orcit{0000-0002-9455-157X}\inst{\ref{inst:ioa}}, 
    	D.~Teyssier\orcit{0000-0002-6261-5292}\inst{\ref{inst:ESAC},\ref{inst:TPZ}},
    	F.~Torra\orcit{0000-0002-8429-299X}\inst{\ref{inst:STARION},\ref{inst:ub},\ref{inst:ieec}},
    	E.~Utrilla\inst{\ref{inst:AURORA}}
    }
    
    \institute{
    	Leibniz-Institut f\"{u}r Astrophysik Potsdam, An der Sternwarte 16, 14482 Potsdam, Germany\label{inst:aip}
    	\and
    	DAPCOM Data Services, Vilabella 5-7, 08500 Vic (Barcelona), Spain\label{inst:dapcom}
    	\and
    	Institut de Ci\`{e}ncies del Cosmos (ICCUB), Universitat de Barcelona (UB), Mart\'{i} i Franqu\`{e}s 1, 08028 Barcelona, Spain\label{inst:ub}
    	\and
    	Institut d'Estudis Espacials de Catalunya (IEEC), c. Esteve Terradas 1, 08860 Castelldefels (Barcelona), Spain\label{inst:ieec}
    	\and
    	European Space Agency (ESA), European Space Astronomy Centre (ESAC), Camino bajo del Castillo, s/n, Urbanizacion Villafranca del Castillo, Villanueva de la Ca\~{n}ada, 28692 Madrid, Spain\label{inst:ESAC}
    	\and
    	Institute of Astronomy, University of Cambridge, Madingley Road, Cambridge CB3 0HA, UK\label{inst:ioa}
    	\and
    	Astronomisches Rechen-Institut, Zentrum f\"{u}r Astronomie der Universit\"{a}t Heidelberg, M\"{o}nchhofstr. 12-14, 69120 Heidelberg, Germany\label{inst:ari}
    	\and
    	Institute for Astronomy, School of Physics and Astronomy, University of Edinburgh, Royal Observatory, Blackford Hill, Edinburgh, EH9 3HJ, UK\label{inst:ifa}
    	\and
    	Department de F\'{i}sica Qu\`{a}ntica i Astrof\'{i}sica (FQA), Universitat de Barcelona (UB), c. Mart\'{i} i Franqu\`{e}s 1, 08028 Barcelona, Spain\label{inst:fqa}
    	\and
    	Leiden Observatory, Leiden University, Einsteinweg 55, 2333 CC Leiden, The Netherlands\label{inst:leiden}
    	\and
    	ATG Europe for 
    	European Space Agency (ESA), European Space Astronomy Centre (ESAC), Camino bajo del Castillo, s/n, Urbanizacion Villafranca del Castillo, Villanueva de la Ca\~{n}ada, 28692 Madrid, Spain\label{inst:ATG}
    	\and
    	Lund Observatory, Division of Astrophysics, Physics Department, Lund University, Box 43, SE-221 00 Lund, Sweden\label{inst:lo}
    	\and
    	Telespazio U.K for 
    	European Space Agency (ESA), European Space Astronomy Centre (ESAC), Camino bajo del Castillo, s/n, Urbanizacion Villafranca del Castillo, Villanueva de la Ca\~{n}ada, 28692 Madrid, Spain\label{inst:TPZ}
    	\and
    	Starion for
    	European Space Agency (ESA), European Space Astronomy Centre (ESAC), Camino bajo del Castillo, s/n, Urbanizacion Villafranca del Castillo, Villanueva de la Ca\~{n}ada, 28692 Madrid, Spain\label{inst:STARION}
    	\and
    	Aurora Technology BV for 
    	European Space Agency (ESA), European Space Astronomy Centre (ESAC), Camino bajo del Castillo, s/n, Urbanizacion Villafranca del Castillo, Villanueva de la Ca\~{n}ada, 28692 Madrid, Spain\label{inst:AURORA}
    }

\date{Received ; accepted }

\abstract 
    {\gaias readout window strategy is overstrained in very dense regions in the sky. Therefore, in addition to standard \gaia observations, Sky Mapper (SM) images were recorded for nine selected regions. The pipeline for service interface function (SIF) images in crowded fields (CF) exploits these images, profiting from the availability of the full 2D information. In total, the CF pipeline has produced astrometric and photometric data for 19,719,087~sources in these regions, published in tandem with this \gaia Data Release 4 (DR4). Here, we discuss the CF data reduction, validate its data products, and introduce their \gaia archive tables.} 
    {The aim is to improve the completeness of the \gaia source inventory in the nine selected dense regions in the sky.}
    {An adapted version of \gaias Source Detection and Image Parameter Determination software located sources in the 2D SIF CF images. These detections were clustered and assigned to newly created CF sources by \gaias cross-match software. Their astrometry was calculated with \gaias Astrometric Global Iterative Solution software, while the photometry was calibrated to the \gdr{4} reference system. The results were validated by comparing them to the public \gdr{4} catalogue and external Hubble Space Telescope data.}
    {For \gdr{4}, 19,719,087~sources were identified in the SIF CF images, 6,992,553 of which are not present in the nominal mission data. Apart from positions and brightnesses, the CF catalogue also contains parallaxes and proper motions. There is no meaningful colour information. While CF source parameters intrinsically have a lower precision than nominal \gaia sources, the gain from the 2D exploitation can more than compensate for this loss in a quarter of cases.}
    {This first publication of CF sources for all selected regions adds great value to the \gaia catalogue. In the centres of the crowded regions, it increases the depth of the combined catalogue by three magnitudes and improves the source density by a factor of 10.}
    \keywords{Methods: data analysis -- Techniques: image processing -- Astronomical data bases -- Catalogs -- Astrometry}
\maketitle

\section{Introduction}

The \gaia Data Release 3 (DR3) catalogue contained 1,811,709,771~sources with most precise astrometry and photometry. In very dense regions though, 
\gaias observation strategy reaches it's limits. Above the source density of 1,050,000~objects deg$^{-2}$ \citep{2016A&A...595A...1G}, the nominal data reduction struggles to capture faint sources, leading to a lower completeness in these regions. For nine such regions, \gaia recorded full 2D images in so-called service interface function (SIF) mode with the Sky Mapper (SM) instrument. These images were processed by the dedicated crowded-field (CF) pipeline, with the results of this procedure presented in this work.

With the \gaia Focussed Product Release \citep[FPR; see][]{FPR_SIF}, the CF pipeline had already released half a million new \gaia sources in the $\omega$ Cen region. For Gaia Data Release 4 \citep[DR4,][]{DR4-DPACP-297}, this data volume has been expanded to include all nine regions observed in the SIF image mode. It contains almost 20~million sources, of which more than half are either not included in the nominal \gaia data (7~million) or provide better astrometry than the nominal sources (3~million).

\section{Input data}

\begin{figure*}
    \begin{center}
    \includegraphics[width=1.0\linewidth]{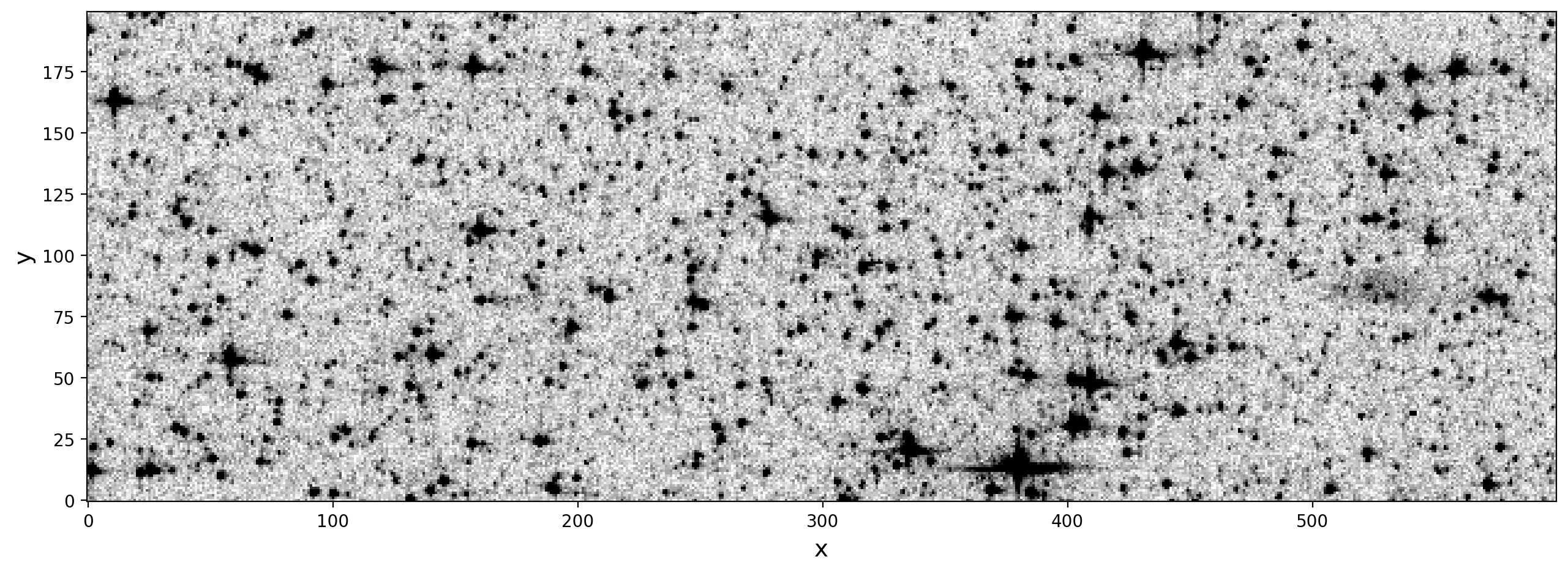}
    \end{center}
    \caption{$600\times200$ sample cutout of a SIF CF image from the Sagittarius I region with \texttt{image\_id} = 1823663252665638201.}
    \label{fig:sif_example}
\end{figure*}

The main input data comprise the SIF images observed with \gaias SM instrument. For this work, we used more than 13,000 images observed in \gaia SIF mode. These images are full charge-coupled device (CCD) readouts. The SM CCDs are always binned in two-by-two pixels, producing images that are 983 samples wide and up to 32,768 samples long. We refer to the first CF publication \cite{FPR_SIF} for more details. An example of such an image is given in \autoref{fig:sif_example}, where we show a small part of one of the images in the Sagittarius I field, $600\times200$ out of $6612\times983$ samples are shown.

\begin{table*}
\caption{Statistical summary of CF data}
\centering
\begin{tabular}{lcrrrrrr} \hline\hline 
                           & First      & Area & \multicolumn{2}{c}{Images} &\multicolumn{2}{c}{Detections} & \multirow{2}*{Sources} \\ 
	Region                 & observation & (deg$^2$) & Observed & Processed & All & Used &  \\ \hline
Baade’s Window (Bulge)     & 2015-02-26 & 1    & 867    & 850    & 187,063,542 & 141,877,462 & 5,433,682  \\
Large Magellanic Cloud     & 2016-09-30 & 2.22 & 2,378  & 2,043  & 189,258,587 & 154,370,495 & 4,523,136  \\
47\,Tuc (NGC\,104)         & 2015-01-13 & 1.72 & 2,261  & 2,089  & 22,235,009  & 16,503,071  & 332,016    \\
NGC\,4372                  & 2016-07-31 & 1.13 & 1,314  & 1,135  & 8,874,668   & 5,690,381   & 140,798    \\
Omega Centauri (NGC\,5139) & 2015-01-02 & 1.83 & 2,329  & 2,122  & 55,343,562  & 42,993,334  & 857,693    \\
M\,4 (NGC\,6121)           & 2016-07-20 & 0.95 & 574    & 537    & 3,352,776   & 2,106,790   & 107,093    \\
M\,22 (NGC\,6656)          & 2016-07-20 & 0.75 & 649    & 649    & 36,653,891  & 28,852,798  & 948,562    \\
Sagittarius I (Bulge)      & 2016-09-13 & 1.1  & 1,014  & 997    & 259,422,624 & 199,965,753 & 5,823,379  \\
Small Magellanic Cloud     & 2016-07-21 & 1.6  & 2,035  & 1,892  & 86,222,767  & 70,191,310  & 1,552,728  \\ \hline
Total                      &            & 12.3 & 13,421 & 12,314 & 848,427,426 & 662,551,394 & 19,719,087 \\ \hline 
\end{tabular}
\label{tbl:images}
\end{table*}

\autoref{tbl:images} lists the nine CF regions, the number of images taken in each of them, and the number of source detections and sources created from them. Not all detections were used to create sources, as we only build sources that withstand the filtering described in \autoref{sec:step:xm}. This table also reports the number of images actually processed, which deviates from the number of observed images by roughly ten percent, as some images were taken at times when the satellite attitude was not available (attitude gaps; see Section 4.3.4 in \citet{2026dr4.reptE...4H}).

For each region \autoref{tbl:images} also states the area covered, as well as the date of the first observation. This is the date of the first image processed and published within DR4. In some regions, earlier images exist but could not be processed. The dates published in the FPR paper refer to the starting date of observations, irrespective of their processing state. 

Throughout the CF processing, only \gaia data was used. Most calibrations were the nominal \gaia ones, with two exceptions -- in \gaias Astrometric Global Iterative Solution (AGIS) software, which provides the astrometric pipeline, a specific calibration update was carried out (see \autoref{sec:step:agis}) and the photometric calibration was conducted as an overlap calibration (described in \autoref{sec:step:photometry}). The \gaia point-spread function (PSF), detector calibrations, attitude data from AGIS, photometry of nominal sources, and many other inputs are described in detail in the \gaia online documentation \cite{2026dr4reptE...9M}.

\section{Processing steps}\label{sec:processing}

The CF processing pipeline produces astrometric and photometric data from raw SIF observations. This is done in several steps, described in this section. First, the images are calibrated and sources are detected within images (\autoref{sec:step:ipd}). Second,  a bounding polygon containing the sky coordinates of the image edges is calculated (\autoref{sec:step:coverage}). Detections are grouped on the sky and these groups are assigned to sources (\autoref{sec:step:xm}). For each source, the astrometric (\autoref{sec:step:agis}) and photometric (\autoref{sec:step:photometry}) properties are produced. Then, the calibrated images, together with image-to-sky transformation coefficients are produced (\autoref{sec:step:images}). Finally, a matching to the nominal \gaia catalogue is carried out, followed by astrometry and photometry for some CF astrometry are added to the main source catalogue (\autoref{sec:step:scon}). For a more detailed description of the CF image processing, we refer to our FPR paper \citep{FPR_SIF} as well as the \gdr{4} online documentation \citep{2026dr4reptE...9M}. The paper at hand, which accompanies the \gdr{4} publication, concentrates on differences and improvements with respect to the FPR processing.

\subsection{Source detection and initial parameter determination}\label{sec:step:ipd}
For the CF images, the source detection is realised by the CF version of the intermediate data update (IDU) software of the source detection and initial parameter determination (IPD).
It is developed and used for the FPR processing, then modified and improved for \gdr{4}.

From the raw SIF observations, the SIF CF IPD pipeline produces a set of source detections. This is achieved in several steps. First, we subtract the bias, correct for the dark signal and estimate the background. Second, the iterative source detection and source parameter estimation is carried out: detected sources are fitted with the PSF in the order of decreasing brightness, taking the best-fit model of all previously fitted sources into account. This allows us to use the information about neighbouring sources in the fit. We repeat PSF fit cycles (from the brightest to the faintest source) four times, before going back to source detection. Now we can use the combined model of all sources (i.e. the scene) and subtract it from the image to detect fainter sources. We repeat source detection and four PSF fit iterations three times. Lastly, we filter the resulting detections, removing those of lower quality. For a detailed description of this pipeline, we refer to \citet{2026dr4reptE...3C}.
The following differences were implemented for DR4 processing: 
\begin{itemize}
    \item A major improvement is the use of a far point spread function (far-PSF) model. This model was calibrated for samples outside the nominal readout window and meant to supplement the already existing nominal PSF model.
    \item A PSF reliability mask was implemented that effectively reduced the nominal PSF window to nine samples in along-scan (AL) direction. Outside this window, the nominal PSF is far less accurate and the Far-PSF model was used for the scene. This decreased the amount of spurious source detections around bright sources. To reduce the computation time, the size of the far-PSF model was adapted to the source brightness. For the brightest sources it could extend up to 1000 samples.  
    \item The number of PSF-fit iterations was increased from two to four. This increased the fit quality, as it allowed us to improve the initial scene three times, instead of just once to account for close-by sources -- the first iteration was used to build a first scene.
    \item At the image border, only a fraction of the PSF model could be used for the fit. As a consequence, the detections located close to the border are typically of low quality. Therefore, all detections within two samples from the image border were removed from the data to reduce the amount of low-quality detections. This margin is reflected in the bounding polygons describing the image geometry and in the coverage maps, but not in the FITS images that are published in full. More details are given in \autoref{sec:dp_CrowdedFieldImageSummary}.
    \item To deal with bright, long, trailing PSF spikes and the tails of bright cosmics some samples were masked. Using these masks, some spurious detections were removed and some good detections got more reliable fits. 
    \item At the edge of the nominal readout window, there were occasional spurious bright detections stemming from the PSF spikes in AL direction. About 5.6 million of these (or roughly $0.6$\,\% of all) detections were removed with an ad hoc filter, using a certain distance, direction and flux difference from the bright source.  
    \item In a few images, there are strong stray-light features that produce thousands of spurious detections. These features cannot easily be accounted for. In a semi-manual procedure 32 images with strong stray-light features were identified, the affected parts of the images were cut and detections in these parts were dropped. The list of these images is provided in the online documentation \citep[Table 9.1 in][]{2026dr4reptE...9M} together with their cut time ranges. During data validation another 80 images were found to be affected by stray-light at a lower level. The detections in these were kept and processed normally.
    \item Baade's window contains the 3rd-magnitude star $\gamma$ Sgr that is located on the edge of the region chosen for CF observations. It is too bright to be accurately detected and modelled by the CF pipeline, and it creates lots of spurious detections and a very low astrometric quality for all sources in the vicinity. For this reason, all detections and hence all sources located in a 20" radius from this star were cut. 
\end{itemize}
In total, roughly 6.2 million out of 848 million detections were filtered out.

\subsection{Coverage calculation}\label{sec:step:coverage}
For all processed CF images, a bounding polygon containing the sky coordinates of the image edges was calculated. For further details, we refer to the FPR paper. A change with respect to the FPR processing \citep{FPR_SIF} is the cut of a two-sample border from each image polygon. This reflects the removal of all detections in this border region (see \autoref{sec:step:ipd}). 

Another change regards coverage gaps that arise from missing attitude or stray-light features. Attitude gaps are problematic because detections in these gaps cannot be used to calculate astrometry. Bright stray-light features make detections themselves highly inaccurate, because they produce a highly varying background signal that is difficult to model. Actually, there was not a single case of an attitude gap covering only a part of an image. In all cases where an image was affected by an attitude gap, the whole image fell into the gap. 

For the stray-light, the situation is different. It can affect only a fraction of an image and did so in 31 out of 32 cases, so that the image and the corresponding bounding polygon were split into two. 

The bounding polygons themselves are not included in the release, but we provide coverage maps produced from the bounding polygons for each CF region as a supplementary data product. They show the combined coverage of all images. We refer to \autoref{sec:dp_CrowdedFieldCoverageMap} and \autoref{sec:dp_CrowdedFieldMOCMap} for more details. 

The area covered by an individual image can be inferred from the image metadata, as in \autoref{sec:dp_CrowdedFieldImage}. However, this metadata refer to the full span of the image and do not include the stray-light gaps, nor the two-sample border margin mentioned in \autoref{sec:step:ipd}.

\subsection{Cross-match}\label{sec:step:xm}
The cross-match assigns detections to physical light sources on the sky, and allocates a unique identifier to each source.
The cross-match processing was done with the same software as for the FPR \citep{FPR_SIF}.
The parameters used for the CF processing deviate from those for the nominal cross-match pipeline. They were slightly modified to account for the much higher source density, accepting the drawback that some of the high-proper motion stars are then missed (see \autoref{sec:issues}).

The total number of scans $N_{scans}$, which is the number of images in which a source could have been observed, is calculated from the bounding polygons (\autoref{sec:step:coverage}) and compared to the number of actual detections of the source $N_{obs}$. To remove likely spurious sources, only sources with ten or more detections and at least 50\,\% of all possible detections are kept. A minor difference with respect to the FPR is the minimum number of detections that was lowered from eleven to ten. The histogram of the $N_{obs} / N_{scans}$ ratio has two very clear peaks at the values zero and one, and small nearly constant values between 0.1 and 0.9. The number of scans is published in the \texttt{crowded\_field\_source} field \texttt{n\_scans} 
and the number of detections in the field \texttt{matched\_transits}. 

The reason to require at least 50\,\% of all possible detections is to prevent duplicated sources in the case of blending: It occurred for certain locations, which, depending on the scan direction, in some images, two sources are resolved and in other images, a single, unresolved source has been reported. In this case, we prefer the CF pipeline to keep either the two resolved sources or the blended one, depending on which case is more frequent; however, we did not keep all three sources.

We note that the value of \texttt{n\_scans} given for a single source might differ from the one reported in the coverage maps at that source's position. This is because the maps provide one single value for a large area, while the true value varies rapidly on scales much smaller than the healpix cell size chosen for the coverage maps. The true number of scans is thus the one reported in the \texttt{crowded\_field\_source} field \texttt{n\_scans}.

The filtering method above reduced the number of sources from almost 60 million to just below 20 million. The majority of the removed sources have just one or very few detections. This explains why, although fewer than 33\,\% of the sources were kept, 78\% of all detections were utilised to build them. The final 20 million sources were built from more than 660 million detections -- while the total number of detections before filtering was 850 million. The filtered-out sources and their associated detections have not been published in DR4.

As reported in \autoref{tbl:images}, the number of published sources differs a lot from region to region. It varies by a factor of more than 50 -- from 107,000 to 5.8 million. This is due to very different source densities in the various regions, but also the size of the regions that varies by a factor of three. The spread in source density within a region can actually differ by more than two orders of magnitude. The biggest spread in source density is found in globular clusters, in which the dense areas are much smaller than the whole region.

\subsection{Astrometric processing}\label{sec:step:agis}

A basic description of the astrometric processing software AGIS for crowded fields can be found in the FPR paper \citep{FPR_SIF}. The major change for \gdr{4} is a calibration update step in AGIS that results in slightly lower uncertainties (see \autoref{sec:valid_astrometry}) and substantially reduces systematic biases.

In order to process the CF sources, AGIS grouped all observations into visibility periods. A visibility period here is defined as a group of observations that is separated from other groups by a gap of at least four days.

As in the FPR processing, the AGIS run used a six parameter solution (position, proper motion, parallax and pseudocolour). 
For numerical stability, and to avoid extreme values of
the pseudocolour, the six-parameter solution uses a Gaussian
prior $\Delta_{\nu eff} \sim  N(0, 0.0852)$, where $0.085\,\mu \textrm{m}^{-1}$ is the typical scatter of the effective wavenumber for faint Galactic
stars. As a consequence, the pseudocolour error cannot exceed
$0.085\,\mu \textrm{m}^{-1}$.

A filter was added to flag sources created from spurious detections in the vicinity of a bright source as spurious. These sources appeared primarily in regions where most images were aligned on two main scan directions. Due to the alignment, spurious detections produced by a given bright source appeared also close-by on the sky, and were thus grouped together by cross-matching. They produced a spurious source with many detections that escaped the filtering by the number of detections listed in \autoref{sec:step:xm}. With the above-described filter they were flagged. Fewer than 250,000~such sources were 
published in DR4 as part of the CF catalogue, 
flagged as spurious in the \texttt{crowded\_field\_source} field \texttt{is\_spurious}.

\subsection{Photometric processing}\label{sec:step:photometry}

The photometric calibration strategy is the same as the one used for the FPR \citep{FPR_SIF}. To create the overlap sample for the calibration, CF sources were matched to the internal intermediate nominal AGIS catalogue with a restrictive matching radius of 50\,mas. The results of this match are not published. The reproducibility here was sacrificed for the ease of scheduling, but the differences between the intermediate and the final AGIS catalogue are deemed small. The calibration procedure is described in more detail in the online GDR4 documentation \citep{2026dr4reptE...9M}, section 9.4.6.

\subsection{Preparation of calibrated images}\label{sec:step:images}
Along with astrometric and photometric measurements resulting from the CF pipeline, we provide the calibrated SIF images in FITS format \citep[for details on the format, see][]{FITS}. Each image is supplied with World Coordinate System \citep[WCS, see][]{WCS1, WCS2} FITS headers, allowing easy mapping of the images to the sky.
We supplement the FITS images with our background estimates and source positions for a handful of bright sources visible within the image.

\subsection{Source consolidation and filtering}\label{sec:step:scon}

During the source consolidation step of the pipeline \citep{2026gdr4.reptE..18U}, the relations between CF and nominal sources were established. 
All nominal \gaia sources are published in the \texttt{all\_source\_astrometry} table, all CF sources are published in the \texttt{crowded\_field\_source} table and the consolidated sources are published in the main DR4 \texttt{gaia\_source} table.

For the source consolidation, a simple positional match with 120\,mas matching distance was used. CF sources that have a match in the nominal catalogue (\texttt{all\_source\_astrometry}) have their \texttt{matched} field set to true. There are more than 13~million CF sources with a nominal match. All matched CF sources have a record (or several records, in case of multiple matches) in the \texttt{all\_source\_match} table. In almost all cases (for more than 12~million sources) the matched nominal source appears in the main DR4 catalogue (\texttt{gaia\_source}). The remaining one million matched nominal sources were not promoted from \texttt{all\_source\_astrometry} to \texttt{gaia\_source} as they do not meet the quality criteria described in \citet{2026gdr4.reptE..18U}. 

The CF sources that were not matched to a nominal source and not marked as spurious were deemed to be newly found \gaia sources. These CF sources have been included as additional sources in the main DR4 catalogue \texttt{gaia\_source}. In this case, \texttt{gaia\_source} is filled solely from \texttt{crowded\_field\_source}, including the CF \texttt{source\_id}.

If a CF source is considered to have better astrometry than their matched nominal source, and the nominal source appears in the main DR4 catalogue \texttt{gaia\_source}, then the astrometry of the nominal source in \texttt{gaia\_source} is replaced with the CF source astrometry. We note that the \texttt{source\_id} of the source is not altered, as it remains the nominal one. The \texttt{source\_id} of the winning CF source is provided in the \texttt{gaia\_source} field \texttt{winning\_source\_id\_astro}. 
In cases where a CF source was of a better quality than a nominal source that was not promoted to \texttt{gaia\_source}, it did not get a chance to enter \texttt{gaia\_source} either.

For photometry, this type of comparison was not done. The nominal photometry in \texttt{gaia\_source} was never replaced by the CF source photometry. In about 550,000 cases, the same CF source was matched to two or more nominal sources. About 110,000 of these sources were regarded to have a better astrometry than all matching nominal sources. In these cases, the astrometry of the CF source was propagated to all nominal sources that were considered inferior.

The complete CF catalogue, including spurious sources and sources not propagated to the \texttt{gaia\_source} catalogue, is provided in the \texttt{crowded\_field\_source} table. Apart from the match between CF and nominal sources, a match between CF sources and sources produced by the source environment analysis pipeline \citep[SEAPipe,][]{2026dr4reptE...7H} was done as well. Also, a simple positional match with 120\,mas matching distance was used. The results of this match are provided in the \texttt{crowded\_field\_source\_environment\_match} table. This table also contains a \texttt{winner} column, indicating which source in the pair is considered to be of better quality.

As for the CF sources, some of the SEAPipe sources -- those SEAPipe sources that were not matched to any nominal source -- were promoted to the main DR4 catalogue \texttt{gaia\_source}. This means that there are 87,970 cases in which both a SEAPipe source and a CF source were not matched to any nominal source; hence, both appear as new sources in \texttt{gaia\_source}, even though they were matched to each other. The reason for this is, that this last match was performed at a later stage, when the main DR4 catalogue was already prepared. It results in two sources in the main catalogue that share a similar astrometry; in other words, these are duplicate sources.

\section{Validation}\label{sec:validation}
For \gdr{4}, the CF pipeline processed more than 12,000 SIF CF images, as shown in \autoref{tbl:images}. In total, it found almost 850~million detections of which roughly six million (0.7\,\%) were removed by the different detection-level filters. After subsequent further filtering, Cross-match created roughly 20 million CF sources using more than 660 million of the detections. These 20 million sources have been published in the CF catalogue \texttt{crowded\_field\_source}.

Roughly 7~million out of 20~million CF sources were classified as new with respect to the nominal \gaia catalogue, and were thus added to \texttt{gaia\_source} as well. From the remaining 13~million sources, the astrometry of 3~million sources was propagated into the main \texttt{gaia\_source} table.

In general, the CF pipeline output is expected to be less accurate than the nominal \gaia catalogue. The reasons are as follows:

\begin{itemize}
    \item The SM CCDs used to obtain the SIF CF images undergo an on-board $2\times2$ pixel binning. Given that the full width at half maximum of the PSF is on the order of two pixels, compared to nominal observations SM observations are slightly undersampled, leading to a factor of about two lower resolution and lower astrometric quality. For SM CCDs, as opposed to Astrometric Field (AF) CCDs, no charge injection is done, which makes SM measurements slightly worse as well \citep{DR4-DPACP-135}.
    \item Due to a different CCD set-up, the total detection noise in the SM CCDs is higher than in the AF CCDs. It is elevated by 25\,\%  when compared to AF1 and by a factor of 2.4 compared to AF2 - AF9. 
    \item As there are nine AF CCDs, for the nominal processing for each transit there are typically nine times more observations available than for the CF processing. Comparing the actual numbers though, for sources in common between the nominal and the CF catalogues, the median number of detections used in AGIS for the former is 'only' 7.5 times higher than the one used for the latter. The factor is lower than nine, because often for a given source in the crowded fields there are more transits available than in AGIS.
    \item For most of the regions, the CF observations started about two years later than the nominal mission, so a shorter time range is available to infer astrometry.
    \item SIF CF images are taken in a broad-band G filter, and colour information is not available. This is partly mitigated by using a pseudocolour as one of the free parameters in AGIS, but this helps only to some extent.
    \item SIF CF images are taken in much more crowded regions than standard nominal data, which means that most detections are affected by blending with neighbouring sources. The usage of the 2D image information helps to reduce the blending effects, but it cannot remove them.
    \item The excess noise calibration \citep[see Section 4.1.7 in][]{2026dr4.reptE...4H} for the SM was not performed in AGIS \citep{DR4-DPACP-208}, which leads to underestimated uncertainties. This especially affects bright stars.
\end{itemize}
\begin{figure}[!b]
    \begin{center}
    \includegraphics[width=1.0\linewidth]{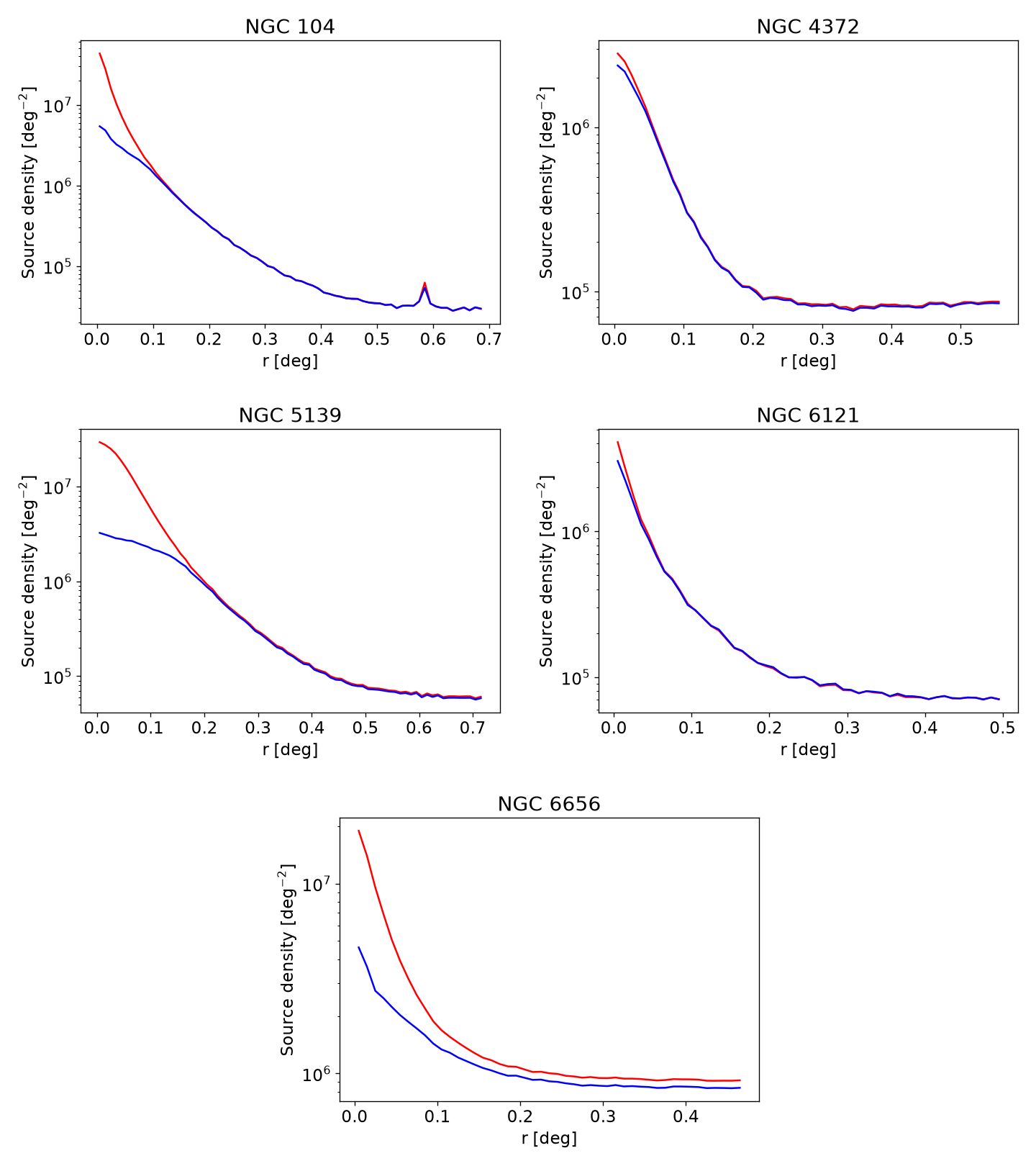}
    \end{center}
    \caption{Source density of nominal data (blue) and CF data (red) as a function of the distance from the cluster centre. Shown are the five globular clusters included in the CF catalogue.}
    \label{fig:density}
\end{figure}

Thus, in general, the CF pipeline yields sources with a worse quality than the nominal pipeline. However, in the case of very dense fields -- which is what the SIF CF images were tailored for -- its accuracy does supersede the nominal one.

\subsection{Catalogue depth}

The depth of the CF catalogue was assessed by comparing it to the depth of the nominal \gdr{4} data (as given in \texttt{all\_source\_astrometry}) and to external catalogues, mainly based on Hubble Space Telescope (HST) data. Our completeness estimates are relative, but still representative: In high-density areas (which are of interest for the CF catalogue), the CF catalogue is much deeper than the nominal data; therefore, the incompleteness of the former can be neglected. Similarly, HST catalogues are much deeper than the CF catalogue in high-density areas; hence, their incompletenesses can also be ignored. \autoref{fig:density} compares the source density of the nominal and the CF catalogue in the globular cluster regions. As expected, CF catalogue contains more objects at densities over $10^6 \textrm{deg}^{-2}$.

A more detailed comparison was done by matching CF sources to nominal sources at the \gdr{4} epoch (2017.5) with a matching radius of 160\,mas. Additionally to the positional matching, a magnitude matching was applied -- the sources had to have magnitudes that agree within three times their combined magnitude uncertainty. This requirement reduced the number of spurious CF sources matching faint nominal sources.

\begin{figure}
    \begin{center}
    \includegraphics[width=1.0\linewidth]{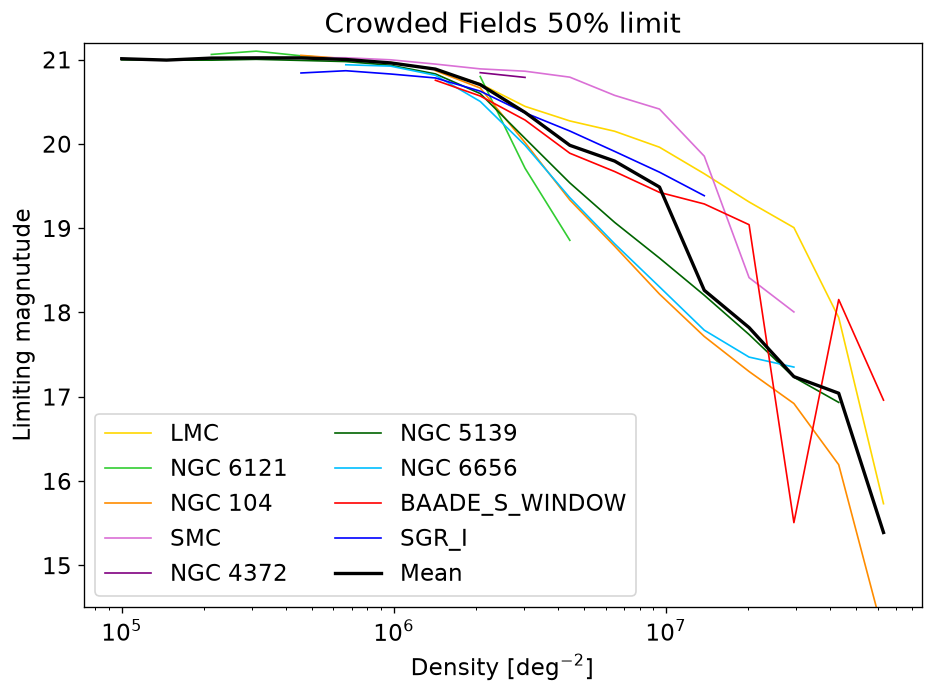}
    \end{center}
    \caption{Magnitude for which the CF source number doubles the number of nominal sources, as a function of CF source density, for all regions individually, and the weighted mean of all regions.}
    \label{fig:depth}
\end{figure}

For each CF region and each source, the local CF source density was computed using the K-neighbour density estimate with K\,=\,100. From these local source densities, density bins were defined. In each density bin we calculated the lowest (brightest) magnitude for which at least half of the CF sources do not have a nominal counterpart. These limiting magnitudes are given for each region in \autoref{fig:depth}. Sudden rapid drops visible in the plot (for example for Baade's window) are outliers due to low number statistics, as for a specific local density some regions contain only a handful of sources.

In the limiting magnitudes there is a clear trend visible: The magnitude decreases with density. 
As expected, in low-density areas, with fewer than $10^6\,\mathrm{deg}^{-2}$ sources, the CF pipeline produces a few new sources with respect to the nominal catalogue only. Here, the limiting magnitude reaches $G=21$, which is the magnitude limit of the crowded fields. 
As density increases, the nominal catalogue suffers more and more from incompleteness, while the CF completeness, limited primarily by blending, is much less sensitive to density. 

The large difference between the regions is caused by differences in their magnitude distributions. A higher number of bright sources leads to a lower magnitude at which CF sources double the number of nominal sources at a given source sky density.

For further validation, several external catalogues were selected, most of them based on HST data. When possible, a previously published, dedicated processing of the observations was used, as this results in cleaner and more complete catalogues. These were matched with the CF catalogue, using the same matching criterium as for the nominal \gaia matching described above. As HST magnitudes differ from \gaia $G$ magnitudes, empirical colour-dependent offsets were added to the HST data, as described in \autoref{sec:hsc_calibration}. The following catalogues were used:

\begin{itemize}
	\item \citet{Bellini2017} and \citet{2024ApJ...970..192H} for NGC\,5139;
	\item \citet{2023AA...672A.161M} for the Large and Small Magellanic cloud (LMC/SMC) clusters;
	\item \citet{2018MNRAS.481.3382N} (HUGS project) for NGC\,104, NGC\,6121 and NGC\,6656;
	\item \citet{2014A&A...567A..69K} and \citet{2002A&A...391..945P} for NGC\,4372. For the latter, astrometry was provided by the authors via private communication.
\end{itemize}

Along with these, for all regions the Hubble Source Catalogue \citep[HSC DR3, ][]{2016AJ....151..134W} was used, which also was the only choice for the two bulge regions.

\begin{figure}
    \begin{center}
    \includegraphics[width=1.0\linewidth]{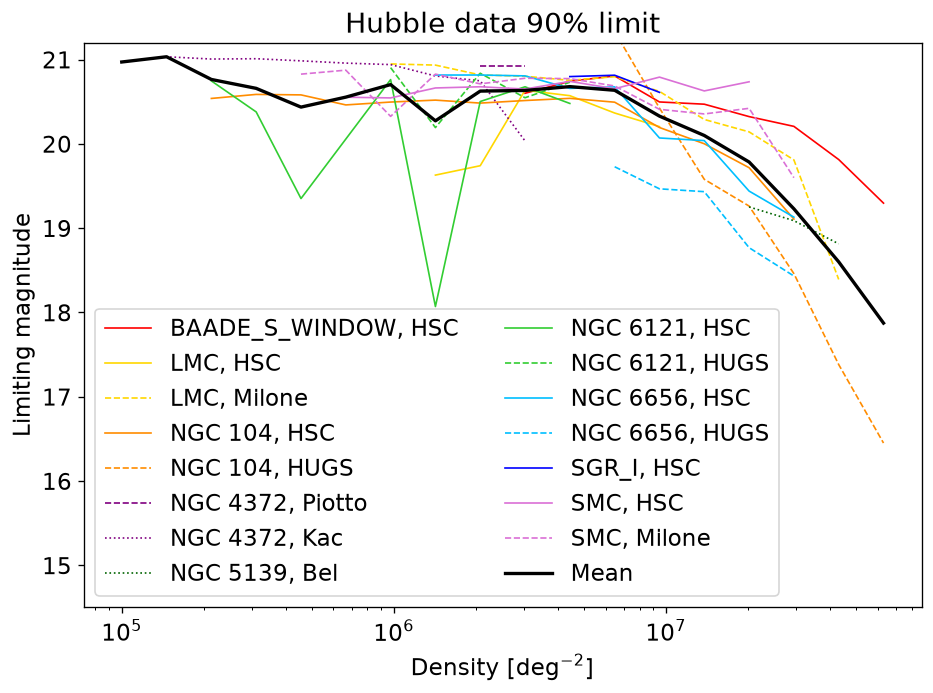}
    \end{center}
    \caption{Magnitude at which the CF catalogue contains at least 90\,\% of HST sources, as a function of CF source density, for all regions individually, and mean of all regions.}
    \label{fig:depth_hst}
\end{figure}

\begin{figure*}
    \begin{center}
    \includegraphics[width=0.48\linewidth]{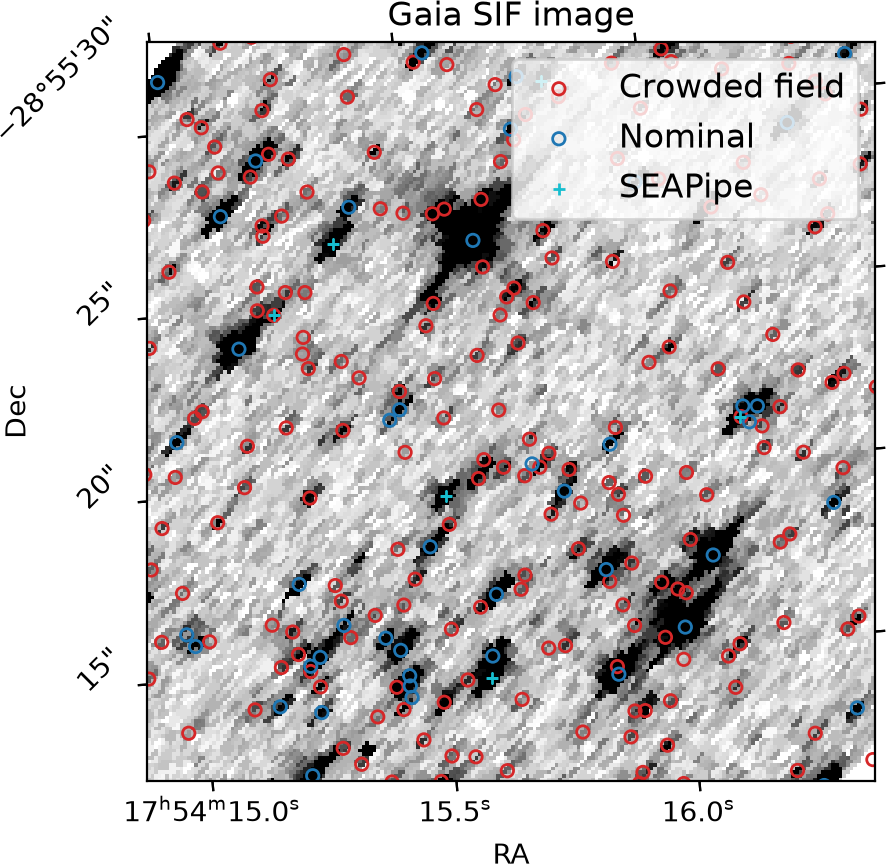}
    \includegraphics[width=0.48\linewidth]{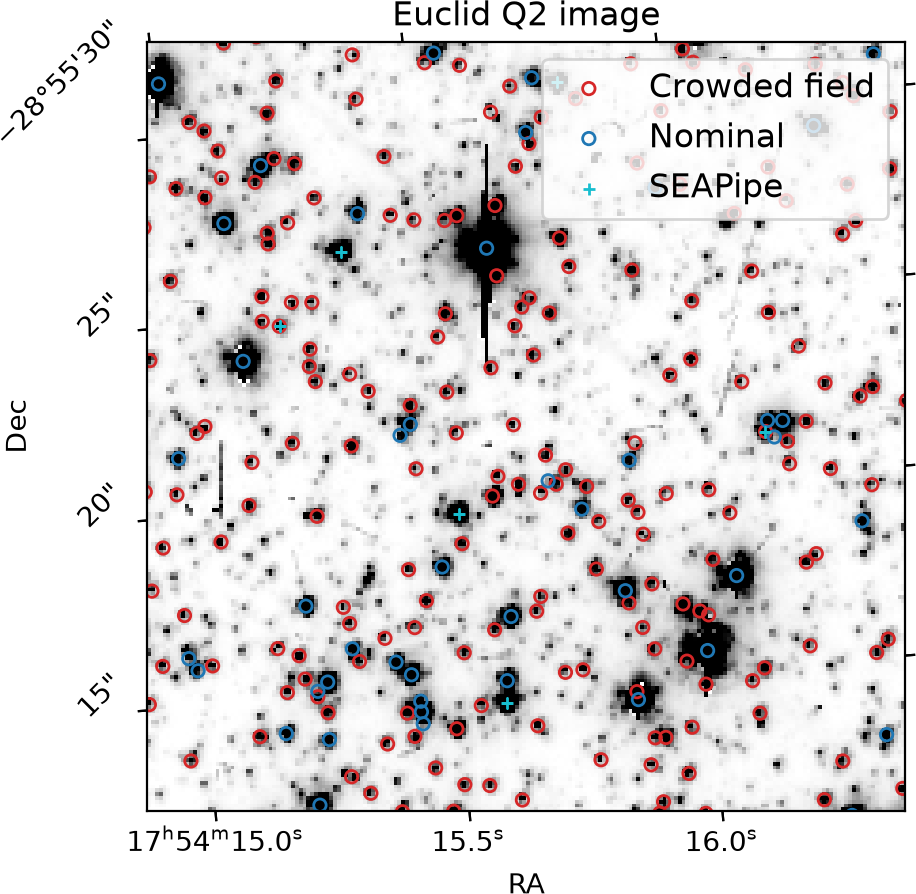}
    \end{center}
    \caption{Image details of the Sagittarius I region from a SIF CF image (left) and an Euclid Q2 image (right) in inverse colours. Over-plotted are sources from the CF (red circles), nominal (blue circles) and SEAPipe (cyan crosses) \gdr{4} catalogues.}
    \label{fig:euclid}
\end{figure*}
\begin{figure*}
    \centering
    \begin{center}
    \includegraphics[angle=0, width=1.0\linewidth]{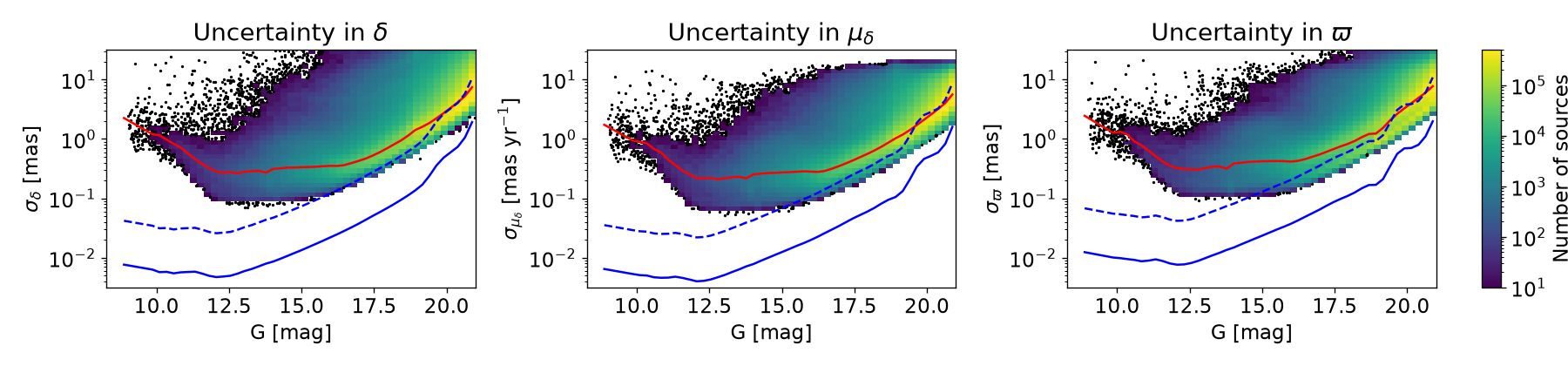}
    \end{center}
    \caption{2D distribution and median (red) of CF uncertainties in declination (left), proper motion in declination (centre), and parallax (right), as functions of $G$ magnitude with log-scaled colour maps. For comparison, we provide the uncertainties for nominal sources in CF regions (solid blue lines) and nominal uncertainties scaled by $2 \sqrt{7.5}$ to account for the pixel binning and different number of observations per source between nominal and CF data (dashed blue lines).}
    \label{fig:uncertainty}
\end{figure*}

As before, the CF data was binned in density. Now in each density bin, the highest (faintest) magnitude for which the CF catalogue contains at least 90\,\% of the HST catalogue sources is plotted. These magnitudes are shown in \autoref{fig:depth_hst} for each region. As in \autoref{fig:depth}, there is a clear trend with density: The CF catalogue depth decreases with density. Sudden rapid drops visible in the plot (for example, for NGC\,6121 data) are outliers due to low number statistics.
 As the HST data have a far better angular resolution than \gaias CF data, this is primarily due to crowding issues in the CF catalogue.

The combination of \autoref{fig:depth} and \autoref{fig:depth_hst} indicates that for densities above $10^7$~sources per square degree in globular clusters the CF catalogue provides lots of new sources with magnitudes as bright as $G = 18$, while being fairly complete down to $G = 20$ for these densities. A similar comparison with the SEAPipe catalogue \citep{2026dr4reptE...7H} verified that only 0.6\,\% of the SEAPipe sources brighter than the 21st magnitude are missing in the CF catalogue -- and these are missed mainly because of the higher spatial resolution of the AF observations used by SeaPipe, so they are unresolved in CF imaging.

We illustrate the content of the CF catalogue in \autoref{fig:euclid}, where details of a SIF CF (left panel) and a Euclid Q2 \citep[right panel]{EuclidQ2} image covering the same part of the sky are shown. We re-scaled and re-projected the SIF CF image to align it with the Euclid one. Visual SIF image distortion is caused by Gaia's CCD pixels being non-quadratic, with a side ratio of about 3:1. Both images are over-plotted with sources from the \gdr{4} catalogue. It is clearly visible that the CF sources (red) dominate the catalogue in this dense area. Even sources that by eye are hard to identify in the SIF CF image are properly assigned in the CF catalogue. The Euclid image (right panel) demonstrates that they are indeed real sources. 

\subsection{Astrometry}\label{sec:valid_astrometry}

For the validation of CF astrometry, it is natural to use the main \gdr{4} catalogue as a reference -- for most of the sources it is expected to be more accurate. In the special case of NGC\,5139, a comparison can also be done with the previously released CF FPR data.
\begin{figure}
    \centering
    \includegraphics[width=1.0\linewidth]{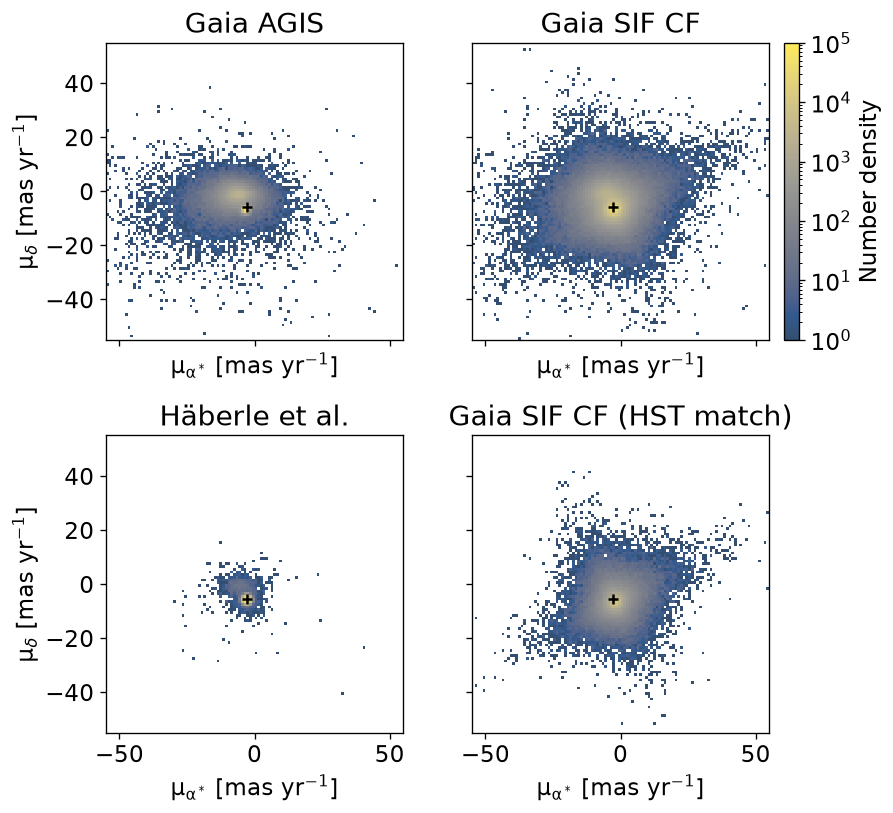}
    \caption{Proper motion distribution for NGC\,5139 for nominal data (upper left), \citet{2024ApJ...970..192H} (lower left) and CF data (upper right: all NGC\,5139 sources; lower right: matches to \citet{2024ApJ...970..192H} data). Crosses indicate measured cluster bulk proper motion ($\mu_{\alpha^*} = -2.89$ \masyr and $\mu_\delta = -5.76$ \masyr. Plots for other regions are given in \autoref{sec:appendix_pm}.}\label{fig:pm_ngc5139}
\end{figure}

\subsubsection{Proper motion}\label{sec:valid_pm}

\autoref{fig:uncertainty} gives an overview of the astrometric accuracy of the overall CF DR4 catalogue. It shows the uncertainties in the declination, the proper motion in declination and the parallax -- the uncertainties in the right ascension and the proper motion in right ascension look very similar, so we decided not to include them in the plot. At the intermediate magnitude range of $12 < G < 16$, accuracies of a few tenths of milliarcseconds are reached in positions and parallaxes, and for proper motions a few tenths of milliarcseconds per year. All the three uncertainties rapidly increase when approaching the faint end of the catalogue. 

For reference, we also plot typical uncertainties in nominal sources in CF regions in \autoref{fig:uncertainty} (solid blue lines). They are substantially lower than the CF data uncertainties, which to large extent is explained by the two-by-two pixel binning of SM CCDs and the lower  number of observations per source ($7.5$ times less on the average) in the CF data. This is illustrated by the plot of the re-scaled nominal uncertainties (dashed blue line). The remaining differences, especially at the bright end, are due to other limitations of CF observations, as listed in the beginning of this section.

\begin{figure}
    \centering
    \includegraphics[width=1.0\linewidth]{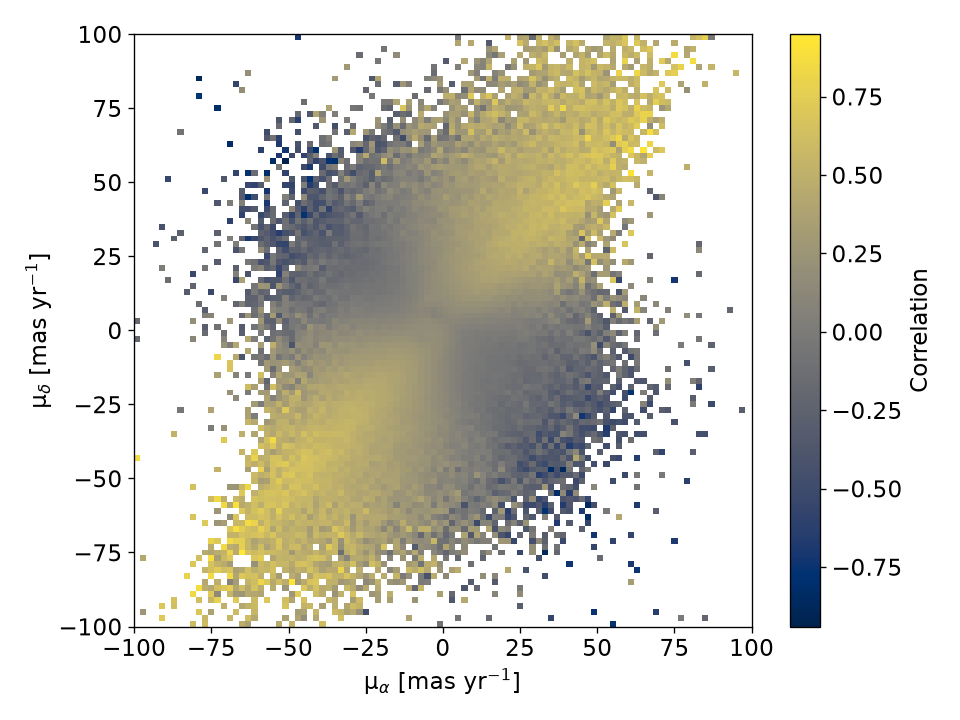}
    \caption{Distribution of mean correlations of proper motions in RA and in Dec for CF data of all nine regions.}\label{fig:pm_corr}
\end{figure}

In \autoref{fig:pm_ngc5139}, we compare the NGC\,5139 proper motion distribution for nominal, \cite{2024ApJ...970..192H} and CF data. This figure is very similar to Figure 8 of the FPR paper. The recent \cite{2024ApJ...970..192H} data features relative proper motions derived from twenty years of HST data collected in the centre of the cluster. A high resolution and a much longer baseline provide much more accurate proper motion measurements shown in the middle panel of \autoref{fig:pm_ngc5139}. The \gaia data come with higher uncertainties, but they cover a larger area. This manifests in the background stellar population being much more visible -- an extended cloud of objects offset with respect to the black cross that marks the mean NGC\,5139 cluster proper motion in the plots. The corresponding plots for the eight other regions are given in \autoref{sec:appendix_pm}. They demonstrate how much larger the scatter in proper motions is in CF data compared to the nominal DR4 data. In some regions, including NGC\,5139, an X-shaped structure can be seen. The same pattern was observed in other \gaia studies, for example, in \citet{2018MNRAS.481.2125B}. This shape is caused by a correlation between the proper motion components in right ascension and declination. These correlations arise from the alignment of the images in which the detections were made -- in some regions, most scanning angles are grouped around two values, which causes higher uncertainties and higher correlations. In \autoref{fig:pm_corr}, which, in turn, is similar to Figure 9 of the FPR paper, we demonstrate that these correlations are indeed higher in the wings of the X-shape.
The scatter in the CF uncertainties is relatively large and varies a lot from region to region. This is due to the different time range of observations, different number of observations used and different alignment of the images.

\begin{figure}
    \centering
    \begin{center}
    \includegraphics[width=1.0\linewidth]{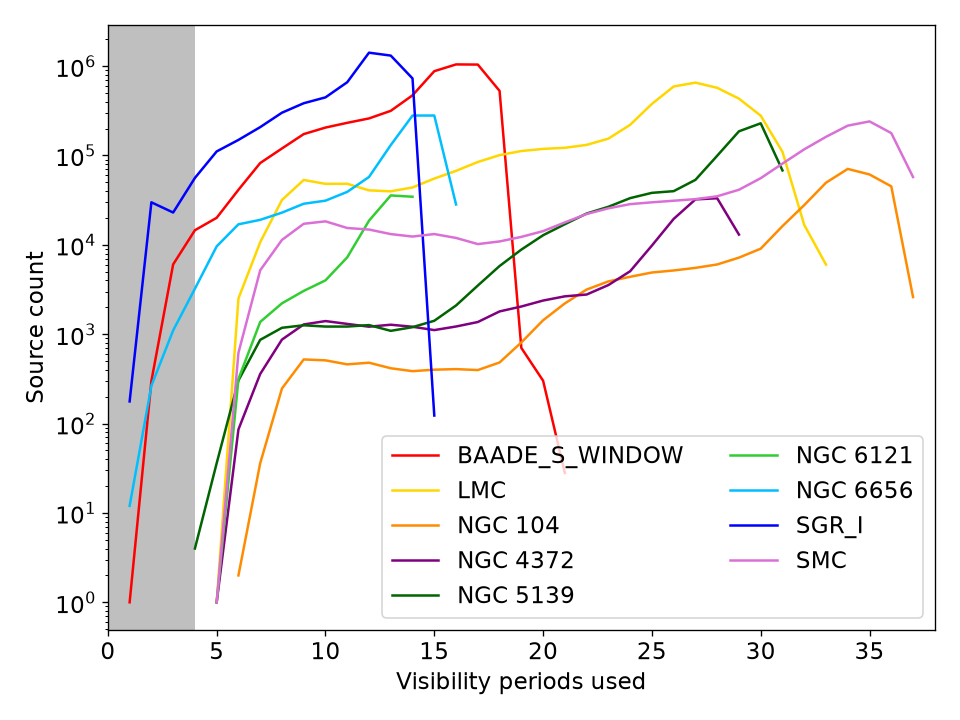}
    \end{center}
    \caption{Number of CF sources versus number of visibility periods for each region. The grey shaded area indicates sources with four or fewer visibility periods that were flagged as spurious.}
    \label{fig:vpused}
\end{figure}

\autoref{fig:vpused} shows the number of CF sources as a function of the number of visibility periods used by AGIS (see \autoref{sec:step:agis}), separately for each CF region. The typical number of visibility periods varies from fewer than 15 for sources in the bulge regions and NGC\,6656 to more than 35 for sources in NGC\,104 and SMC. Each region has a broad maximum followed by a rapid drop towards larger values. This is caused by coverage inhomogeneities, which produce small patches with slightly more detections than usual for a given region. We refer to the coverage map example in \autoref{fig:coverage}. The consequence of this is a large variation of astrometric uncertainties from region to region. Even within a given region, more visibility periods produce more accurate astrometry.

\begin{figure}
    \centering
    \includegraphics[width=0.95\linewidth]{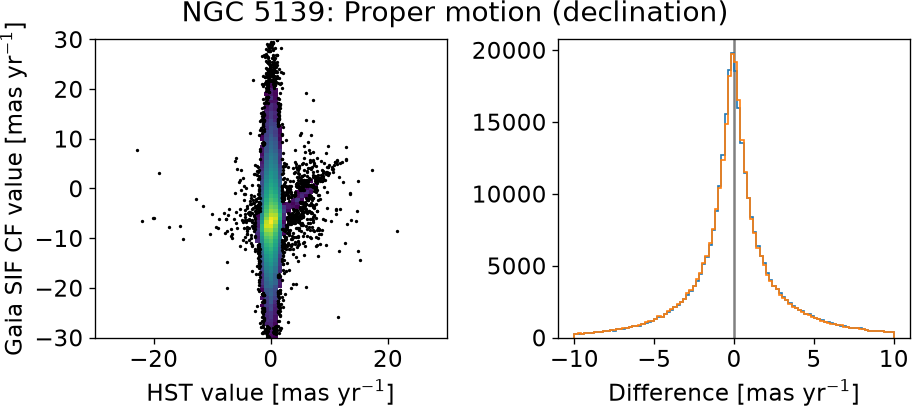} 
    \includegraphics[width=0.95\linewidth]{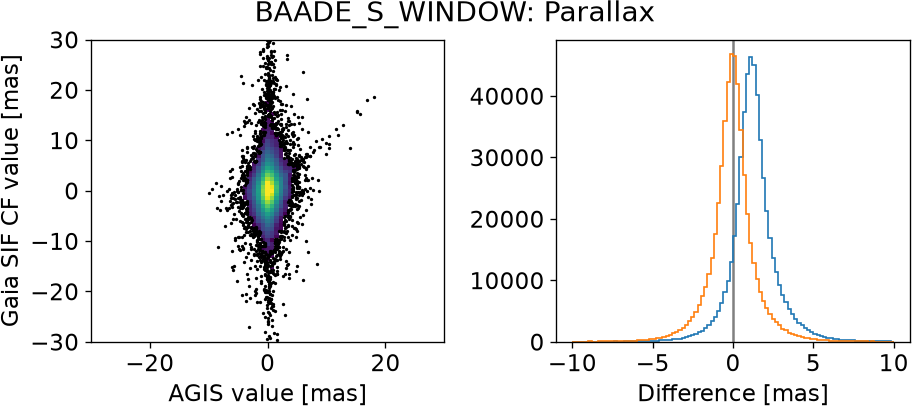} 
    
    \includegraphics[width=0.95\linewidth]{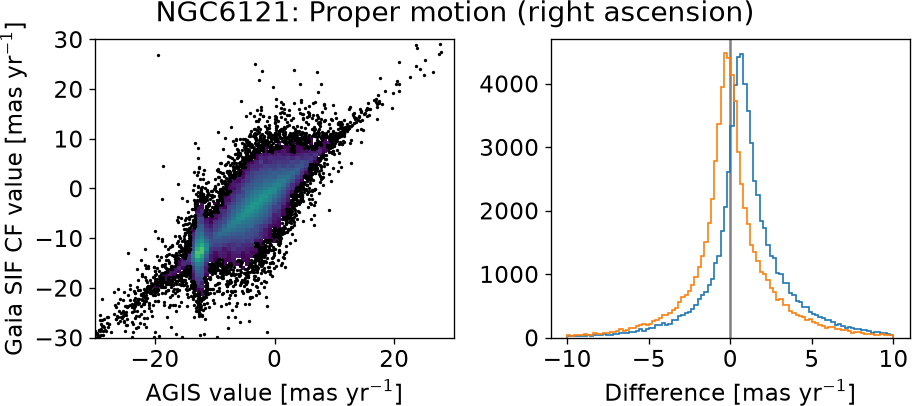} 
    \caption{Comparison of astrometric measurements: proper motion in declination as measured by \citet{2024ApJ...970..192H} and CFs pipeline in NGC\,5139 (top); parallax as measured by nominal \gaia astrometry and CFs pipeline in Baade's window (middle); and proper motion in right ascension as measured by nominal \gaia astrometry and CFs pipeline in NGC\,6121. Left: density plots of both values. Right: difference before (blue) and after (orange) astrometric bias correction, see \autoref{sec:appendix_bias}.}
    \label{fig:val:pm}
\end{figure}

In \autoref{fig:val:pm} we compare astrometric parameters derived by CFs pipeline with those from other data. It is clear, and to be expected, that CFs astrometry suffers from much higher uncertainties.

\begin{figure}
    \begin{center}
    \includegraphics[width=1.0\linewidth]{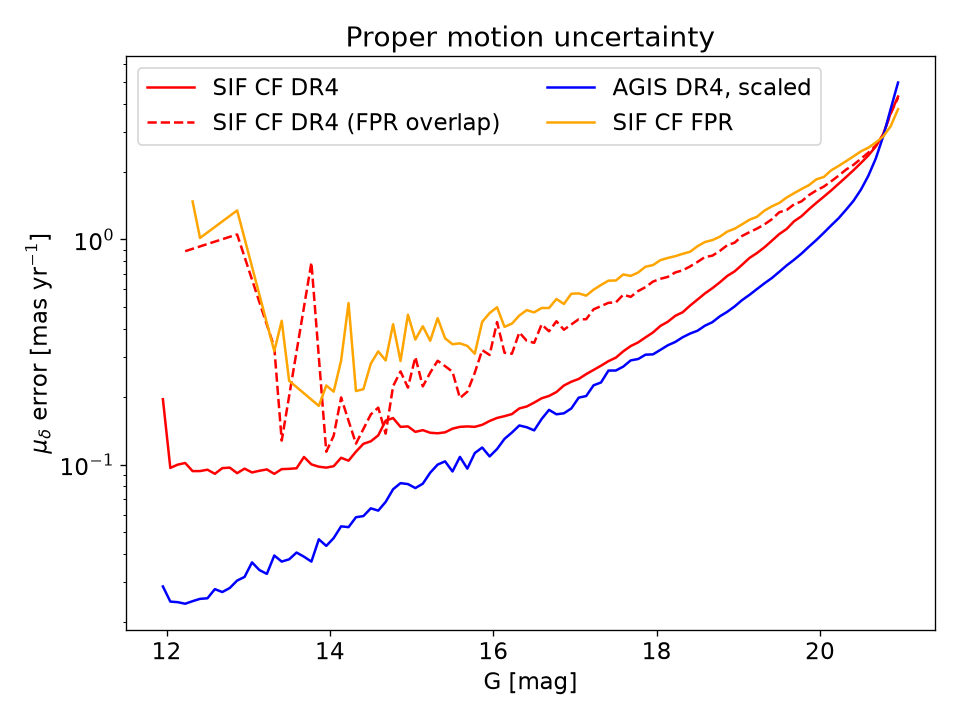}
    \end{center}
    \caption{Uncertainties in proper motion in declination as a function of $G$ magnitude. Shown are values for the CF DR4 catalogue (red), CF FPR catalogue (orange), CF DR4 sources in common with the FPR (dashed red) and nominal \gdr{4} scaled to CF characteristics (blue).}
    \label{fig:fpr_compare}
\end{figure}

\autoref{fig:fpr_compare} compares the uncertainties in proper motion in declination for the DR4 CF catalogue with those from the FPR and the main \gaia DR4 catalogue.
It is expected that the nominal proper motion uncertainties for sources from \gaia DR4 are much smaller than the CF proper motion uncertainties. In general, the \gaia DR4 astrometry from the CF pipeline (red) is at least six times less accurate than the nominal one. The blue line shows the nominal DR4 proper motion uncertainties scaled by a factor of six to account for the $2\times2$ binning in the SM CCDs and the $\sqrt{7.5}$ times more accurate astrometry due to the nominal data having approximately 7.5 times more detections, as explained in the beginning of \autoref{sec:validation}. Comparing the proper motion uncertainties in the \gaia DR4 CF catalogue (red) to these scaled-to-CF-characteristics uncertainties (blue), they reach similar values. 

We observe a similar pattern in other astrometric quantities. If we scale the nominal uncertainties in position, parallax and proper motion in right ascension to CF-characteristics, they reach comparable values as well.

The proper motion uncertainties in the CF FPR catalogue are presented in orange. These should not be directly compared to the proper motion uncertainties in the CF DR4 catalogue (red) though, as the FPR sub-sample (orange) contains only sources that were not yet released in the nominal \gaia DR3. These sources are systematically fainter, located in the most crowded parts of the Omega Centauri cluster and thus have higher proper motion uncertainties by definition. 
The dashed red line in \autoref{fig:fpr_compare} shows the uncertainty in CF DR4 proper motion data, when limited to those sources that were included in the FPR. Comparing the proper motion uncertainties in the FPR sub-sample in DR4 (dashed red) with the proper motion uncertainties in the FPR sample (orange) illustrates the true increase in precision.
The reason for the CF DR4 proper motions being slightly better defined than those in the FPR are primarily better AGIS calibrations. We would like to remind that the CF processing used the full DR4 amount of 66~months of data for the FPR already, so there is no improvement due to a larger time range between FPR and DR4 for the crowded fields.

\subsubsection{Astrometric biases}

The CF DR4 catalogue has astrometric biases in respect to the nominal DR4 catalogue.
Using only matched pairs of DR4 CF sources and DR4 nominal sources, the astrometric biases between the two catalogues can be measured. They can be approximated relatively well by a linear function. In \autoref{sec:appendix_bias} we provide the coefficients for linear fits to the astrometric biases as a function of the source $G$ magnitude. 

The astrometric biases should not be confused with the parallax bias measured in the nominal DR4 data that is reported in \cite{DR4-DPACP-207}. The coefficients provided here are only meant to help aligning CF and nominal data. 
Strictly speaking, the nominal parallax bias is not applicable to the CF data, as it was derived empirically for measurements in the AF CCDs, while CF data have been observed in the SM CCDs. Yet it is important to remember that, once the CF astrometric bias is corrected for, the CF source astrometry becomes tied to the nominal astrometry -- with potential residual biases on the same scale as the nominal ones. For some regions, there is also a non-negligible spatial variation of the bias (around 0.2 mas for positions and parallaxes, and 0.15 \masyr for proper motions). However, this is less simple to correct. 

\subsubsection{Astrometric uncertainties}\label{sec:astro_uncertainties}

The astrometric uncertainties that we provide for the CF data are reliable. To verify this, we used the overlap between CF and nominal data. For sources in this overlap sample, we calculated the differences between bias-corrected CF values $v$ for position, proper motion and parallax and their corresponding values from the nominal catalogue, $v_0$. The normalised uncertainties were derived by dividing the differences by the combined uncertainty of both catalogues ($\sigma_v$ and $\sigma_{v_0}$) as
\begin{equation}
    \Delta v' = \frac{v - v_0}{\sqrt{\sigma_v^2 + \sigma_{v_0}^2}}.
\end{equation}
In case the uncertainties are accurate, the standard deviation of $\Delta v'$ should be unity. For the CF data, these standard deviations typically range between 1.0 and 1.1 for all astrometric quantities in all regions. Given that $\sigma_v \gg \sigma_{v_0}$ in most cases, we can assume that deviations from unity are mainly due to incorrect estimates of $\sigma_v$. As these deviations are small (10 percent or lower) we conclude that the CF uncertainties are reliable.

\subsection{Photometry}\label{sec:valid_photometry}

Photometry was obtained for all CF sources using an overlap calibration with nominal \gdr{4} data (see \autoref{sec:step:photometry}). The mean magnitudes of the CF sources are provided in the \texttt{crowded\_field\_source} field \texttt{phot\_g\_mean\_mag}. Similar to what is provided in \texttt{all\_source\_photometry}, statistical quantities of the flux (mean, median, quartiles and higher moments) are provided for CF sources as well.

\begin{figure}
    \begin{center}
    \includegraphics[width=1.0\linewidth]{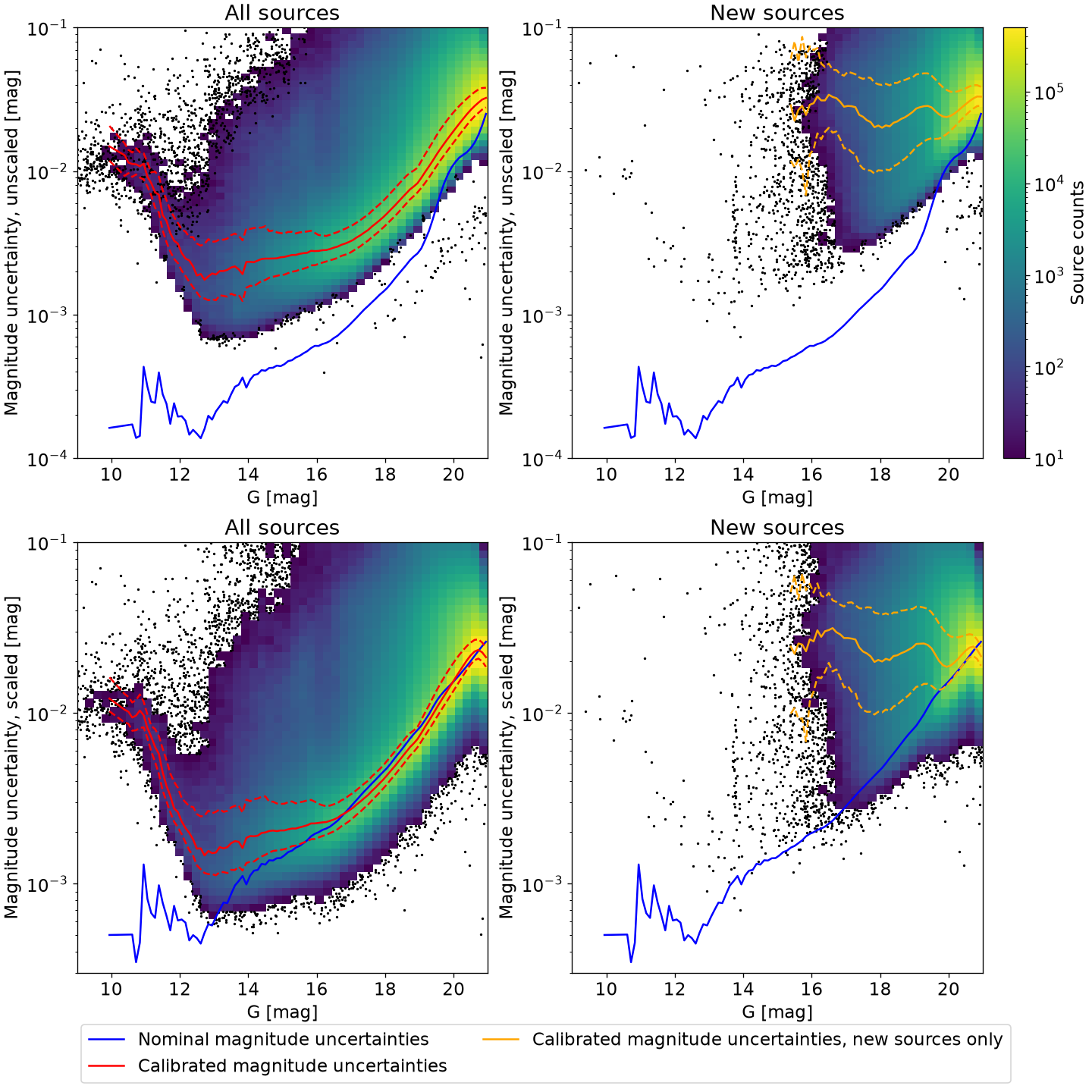}
    \end{center}
	\caption[CF magnitude uncertainties]{
    Magnitude uncertainties for CF sources. Colour maps show photometric uncertainties in all (left) and new (right) CF sources, original uncertainties (top) and uncertainties scaled to 50 observations per source (bottom), a typical number of CF observations. Over plotted are median values (red and orange solid lines), first and third quartiles (dashed red and orange lines), and nominal \gdr{4} median photometric uncertainties (blue lines). 
    }
	\label{fig:gmagerr}
\end{figure}

\autoref{fig:gmagerr} presents the photometric uncertainty in the DR4 CF sources over magnitude. 
The upper left panel shows how the median photometric accuracy of the CF catalogue (red and orange lines) compares to the nominal DR4 catalogue (blue line). As expected, there is a substantial difference in quality between the CF and the nominal catalogue. This is mainly due to the difference in the number of observations: nominal data contains approximately 7.5 times more observations per source (see \autoref{sec:validation} for explanation). 

This can be seen in the lower left panel of \autoref{fig:gmagerr}, in which the red line gives the photometric accuracy of the CF catalogue when scaled to 50~observations per source, which is the typical number of observations available in the CF pipeline. The scaling was applied to remove variations in uncertainty caused by a different number of observations per source, as seen in \autoref{fig:vpused}. As 50~observation per source is a typical value for the CF sources, the difference between the distributions of the scaled and unscaled uncertainties for these sources is not as large as for the nominal ones. Still, the distribution becomes more concentrated around the median trend once the scaling is applied. Scaled to 50~observations, the median CF magnitude uncertainty (red line) meets the nominal uncertainty (blue line) in the fainter half of the magnitude range.

The right panels of \autoref{fig:gmagerr} contain the same plots, but here the data was limited to new CF sources only, where new means that the CF source was not matched to any source in the nominal \gdr{4} catalogue. Here, the uncertainties are larger. They are caused by the fact that the new CF sources (i.e. those that were not observed with the nominal pipeline) stem from high-density areas, where it is extremely difficult to get reliable photometry. The lower right panel gives the uncertainties for new CF sources, scaling them to 50~observations. Even though the accuracy improves slightly, it is still far from the nominal precision in the entire magnitude range covered .

\subsection{Epoch data}\label{sec:valid_epoch}

For all CF sources, epoch data was produced. The procedure was the same as that applied to the nominal DR4 data. 
\begin{figure}
    \begin{center}
    \includegraphics[width=1.0\linewidth]{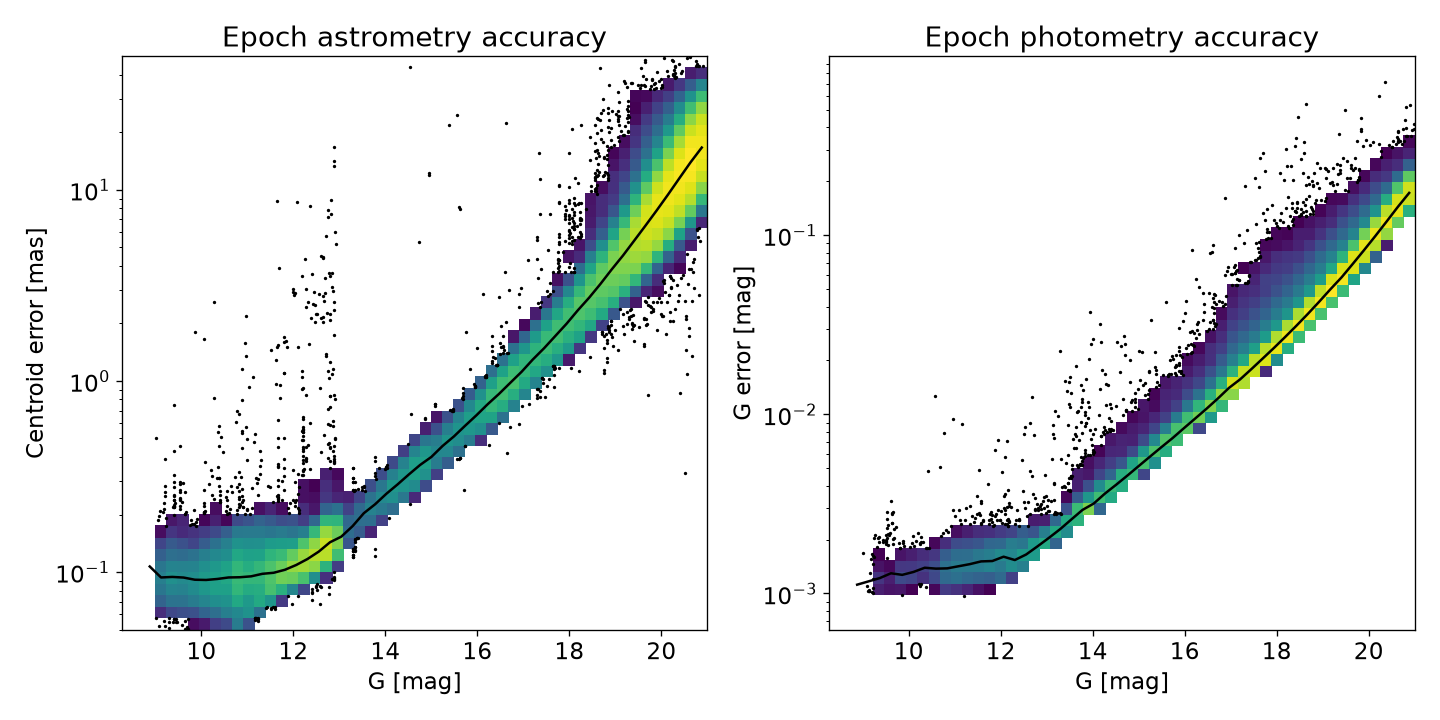}
    \end{center}
	\caption{Uncertainty in CF epoch astrometry (left) and epoch photometry (right) as a function of magnitude.}
	\label{fig:epoch}
\end{figure}

In \autoref{fig:epoch}, the accuracy of epoch astrometry (left panel) and epoch photometry (right panel) is given as a function of magnitude for a subset of 200,000~sources for photometry and 50,000~sources for astrometry. The subset sizes are limited simply by the availability of data at the time of writing and should not impact the result shown.

The uncertainty in the CF epoch astrometry and epoch photometry strongly depends on the magnitude. 
The best possible accuracy that is reached by the CF epoch data -- for a single bright observation with $G < 12$ mag -- 
is of 0.1\,mas in position and of about one millimagnitude in photometry.

\subsection{Coverage}\label{sec:valid_coverage}

The information about the coverage of a certain location by CF images is provided in the coverage map (see \autoref{sec:dp_CrowdedFieldCoverageMap}): The coverage map comes as a table containing all HealPix level 12 cell numbers that were observed in CF mode together with the medium number of scans of these cells.

However, the provided number is a first estimate of the actual number of images covering a specific location only, because the HealPix cells are too large to fully capture all variations of the actual number of scans. This is especially true close to the region borders where the number of scans drops rapidly. A more accurate value for the actual coverage of a specific source can be found in the \texttt{crowded\_field\_source} field \texttt{n\_scans} (see \autoref{sec:step:xm}).

In addition to the coverage map, multi-order coverage (MOC) maps have also been provided (see \autoref{sec:dp_CrowdedFieldMOCMap}). As in the case of the coverage map, the MOC maps cannot truly reproduce all small-scale variations of the coverage and are meant to serve as a first estimate only.

\subsection{Images}\label{sec:valid_image}

For the calibrated images, the quality of the WCS headers was probed by applying a sky-to-image transformation to selected sources with the WCS fit, and then comparing the predicted image positions with the observed ones. Here, some non-linear dependencies were found in the residuals. They are on the level of 0.03~samples, which is at least one order of magnitude smaller than the scatter in the residuals. Therefore to keep the WCS headers simple, non-linear parameters were not included. If needed, these non-linear coefficients can be derived from the bright source positions that are provided together with the FITS files.

\section{Data products}\label{sec:data_products}

In \gdr{4}, CF sources are released for all nine regions observed in the SIF CF image mode. The published CF catalogue includes astrometry and photometry for all sources, coverage maps and multi-order coverage maps for the CF regions, the pre-calibrated SIF CF images, and astrometric and photometric epoch data.

\begin{table*}
    \centering
    \caption{List of all CF data products}
    \begin{tabular}{lllrp{6.5cm}} \hline\hline  \\
        Data product  & Distributed as & Format & Object count & Description \\
         \hline
        CrowdedFieldSource & Archive table\tablefootmark{a} & table & 19,719,087 & Astrometry \& Photometry of all sources detected in CF images.  \\
        CrowdedFieldCoverageMap & Archive table\tablefootmark{a} & table &67,851 & Number of images covering each level 12 HealPix cell of CF regions.  \\
        CrowdedFieldImageSummary & Archive table\tablefootmark{a} & table &12,314 & Searchable metadata of the CF FITS images \\ 
        \hline
        CrowdedFieldImage           & DataLink product\tablefootmark{b} & fits &12,314  & Calibrated images built from SIF CF image data.\\
        CrowdedFieldEpochAstrometry & DataLink product\tablefootmark{c} & table &662,551,394 & Positional measurements for each observation of each source. \\
        CrowdedFieldEpochPhotometry & DataLink product\tablefootmark{c} & table & 662,551,394 & Calibrated magnitude for each observation of each source. \\\hline
        CrowdedFieldMOCMap & Auxiliary data\tablefootmark{d} & fits & 9 & International Virtual-Observatory Alliance MOC map, one per region\\
        \hline
    \end{tabular}
    \label{tbl:products_summary}
    \tablefoot{
    \tablefoottext{a}{Available in the \gdr{4} archive database}
    \tablefoottext{b}{Distributed as DataLink product for CrowdedFieldImageSummary}
    \tablefoottext{c}{Distributed as DataLink product for CrowdedFieldSource}
    \tablefoottext{d}{Distributed as \gdr{4} auxiliary data on https://www.cosmos.esa.int/web/gaia/dr4-auxiliary-data}}
\end{table*}

\autoref{tbl:products_summary} summarises all CF data products that are released in \gdr{4}. It lists their format, distribution and number. Not all of these data are available as tables in the \gaia archive: 
The main CF catalogue \texttt{crowded\_field\_source} is distributed as a table in the \gaia archive. Linked to it are the epoch data, \texttt{crowded\_field\_epoch\_astrometry} and \texttt{crowded\_field\_epoch\_photometry}, that are provided as DataLink products for \texttt{crowded\_field\_source}. 
Another table in the \gaia archive contains the meta data for the calibrated CF images, \texttt{crowded\_field\_image\_summary}. Linked to this meta data are the calibrated image FITS files themselves, \texttt{crowded\_field\_image}. They are provided as DataLink products for \texttt{crowded\_field\_image\_summary}.
While the coverage map is provided directly in the \gaia archive as \texttt{crowded\_field\_coverage\_map},
the CrowdedFieldMOCMaps, that are given as FITS files, can be downloaded directly from the \gdr{4} auxiliary data webpage\footnote{https://www.cosmos.esa.int/web/gaia/dr4-auxiliary-data}.

Two of the data products, the CrowdedFieldMOCMaps and CrowdedFieldImages, are distributed in the FITS format. Please consult \cite{FITS}, and \autoref{sec:dp_CrowdedFieldImage} and \autoref{sec:dp_CrowdedFieldMOCMap} for further details. Below, we give a brief description of the CF data products. More detailed information can be obtained in the \gdr{4} online documentation\footnote{https://www.cosmos.esa.int/web/gaia/data-release-4}:

\subsection{CrowdedFieldSource}\label{sec:dp_CrowdedFieldSource}
The \texttt{crowded\_field\_source} archive table is the main data product of the CF pipeline. It contains astrometric and photometric data for all sources produced from CF observations. Though this catalogue was cleaned up before publication (see \autoref{sec:processing}), it might still contain spurious sources. 

This data product contains many more objects in the covered regions than the nominal catalogue, but the increased depth comes with a price. First of all, as shown in \autoref{sec:valid_astrometry}, the astrometric accuracy is lower. Second, as observations were obtained with Sky Mapper CCDs only, no BP/RP photometry or XP spectra are available. We strongly discourage the attempt to use the pseudocolour listed in the table as a colour proxy for CF sources, as this value has a very large uncertainty.

The CF source table is distributed directly in the \gdr{4} archive. An example of an archive query for \texttt{crowded\_field\_source} is given in \autoref{sec:query}.

\subsection{CrowdedFieldCoverageMap}\label{sec:dp_CrowdedFieldCoverageMap}
The archive table \texttt{crowded\_field\_coverage\_map} contains all level 12 HealPix cells that were observed in SIF CF mode together with the number of images covering this cell. Using level 12 HealPix cells, the coverage map offers a resolution of approximately 1 arcminute. The coverage map is one single table that includes all HealPix cells touched by any of the nine selected CF regions.  

\begin{figure}
    \begin{center}
    \includegraphics[width=1.0\linewidth]{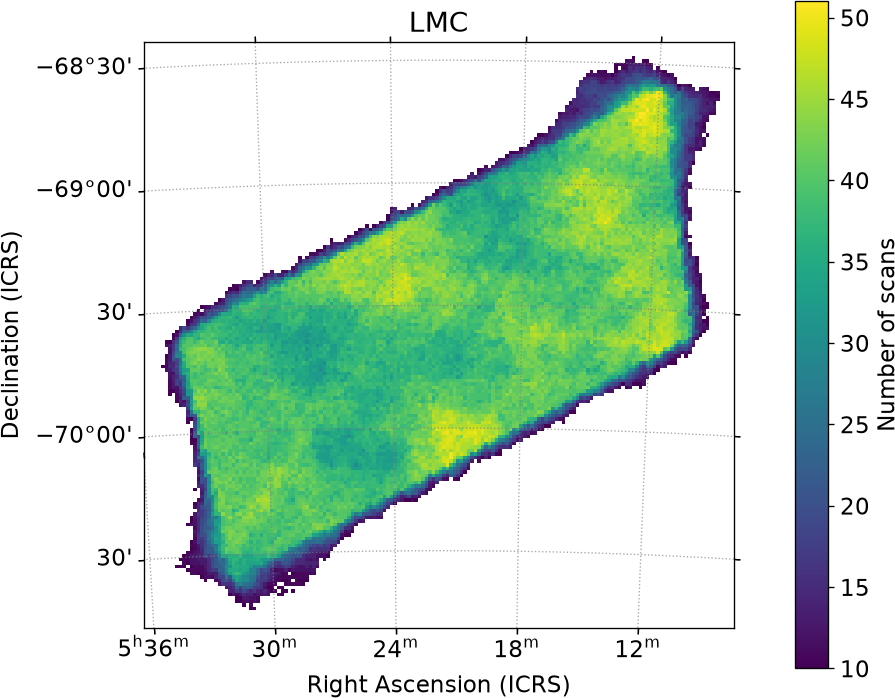}
    \end{center}
	\caption{Plot of the coverage map table for the Large Magellanic Cloud.}
	\label{fig:coverage}
\end{figure}

As an example, a plot of the coverage map table featuring the entries for the Large Magellanic Cloud is shown in \autoref{fig:coverage}. It shows how inhomogeneous the coverage is; the scan patterns are clearly visible.

\subsection{CrowdedFieldImageSummary}\label{sec:dp_CrowdedFieldImageSummary}
The \texttt{crowded\_field\_image\_summary} is published as an archive table and contains the metadata of \texttt{crowded\_field\_image} (\autoref{sec:dp_CrowdedFieldImage}), which are the calibrated SIF CF images. Other than the calibrated image FITS files, the \texttt{crowded\_field\_image\_summary} is searchable. It contains the CF region, in which the image was taken, the observation time range, the image dimensions and the CCD properties: row and column number, as well as CCD gain and total detection noise as it is used in the IPD processing. For convenience, also the image centre position on the sky and the average scanning angle is given, and for a more accurate mapping, the coordinates of the image boundaries are provided as well.

\subsection{CrowdedFieldImage}\label{sec:dp_CrowdedFieldImage}
The \texttt{crowded\_field\_image} data are the calibrated images in FITS file format, obtained from the raw SM observations in SIF CF mode. They are provided as DataLink product for their meta data \texttt{crowded\_field\_image\_summary} (\autoref{sec:dp_CrowdedFieldImageSummary}). Each FITS file has three extensions, called header and data units (HDU) in \citet{FITS}. The first extension contains the calibrated image data, with a header containing the WCS parameters, most of the metadata from \texttt{crowded\_field\_image\_summary} and standard FITS entries, as seen in Table 9.6 in \citet{2026dr4reptE...9M}. The images were not re-binned or re-sampled. They vary in length between 103 and 32768 samples, while the width is defined by the CCD size and fixed to 983 samples in all cases. The second extension contains a table of image and sky coordinates for a selected number of bright sources. The third one contains a table of background levels estimated on a regular grid, that allows to estimate the background anywhere within the image using 2D interpolation, as it was done in our processing \citep[see Section 9.4.1.1 in][]{2026dr4reptE...9M}. 
These data allow the user to independently process the images. 

\begin{figure*}
    \centering
    \includegraphics[width=0.95\linewidth]{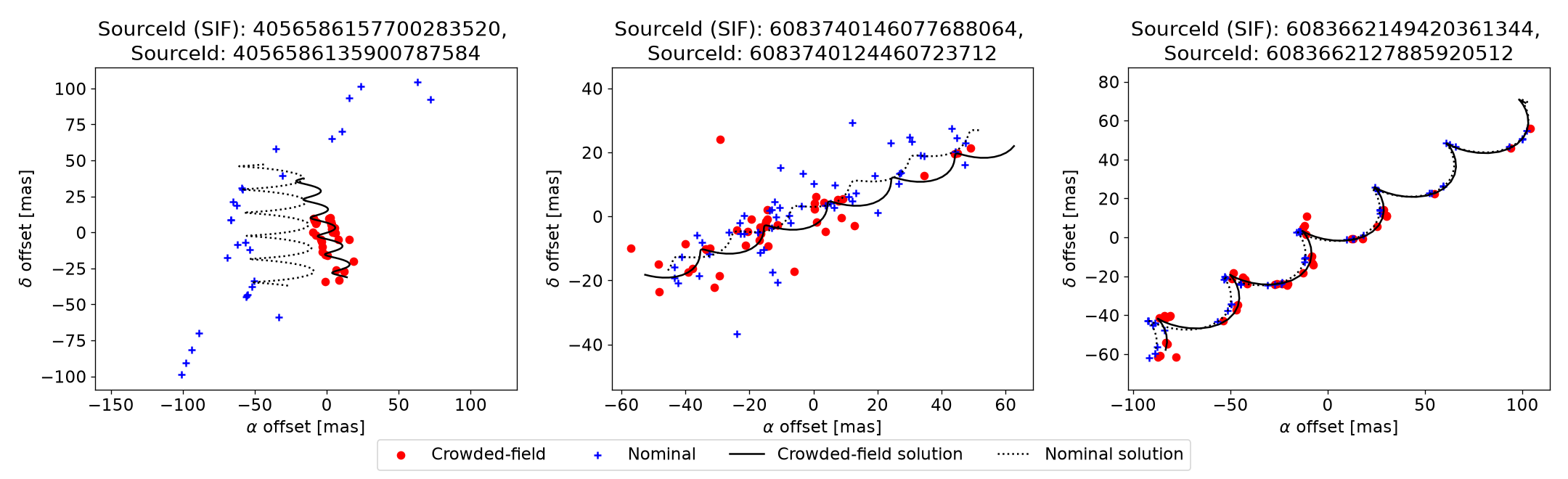}
    \caption{Three examples of epoch astrometry for CFs data (red dots), nominal data (blue dots) and the prediction from the CF astrometric solution (black line) and the nominal astrometric solution (black dotted line) for epochs between 2014.5 and 2020.0.}
    \label{fig:epoch_astrometry}
\end{figure*}
\begin{figure*}
    \begin{center}
    \includegraphics[width=0.3\linewidth]{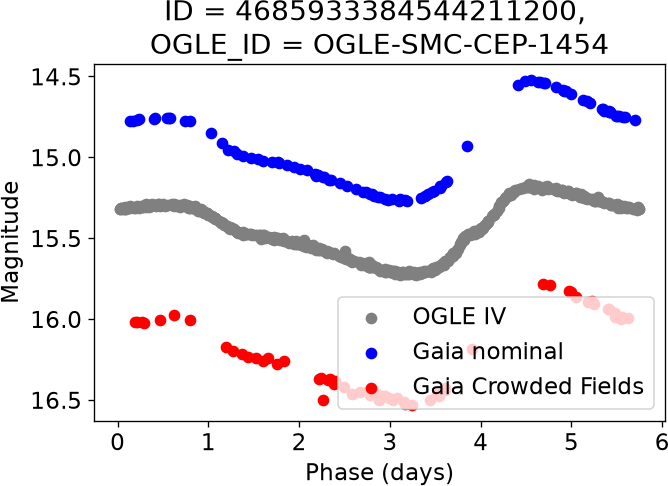}
    \includegraphics[width=0.3\linewidth]{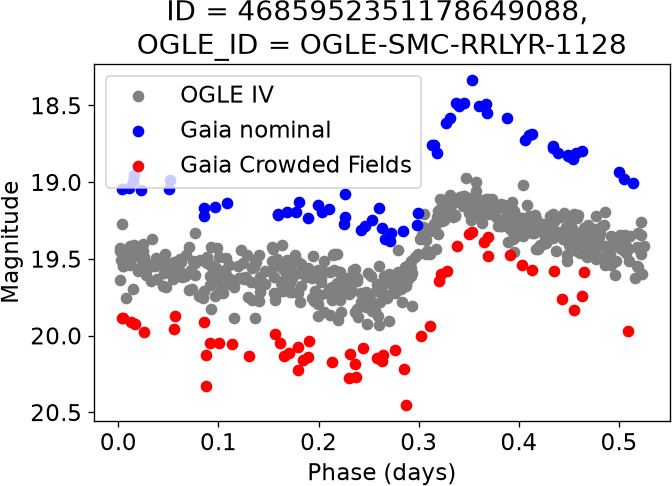}
    \includegraphics[width=0.3\linewidth]{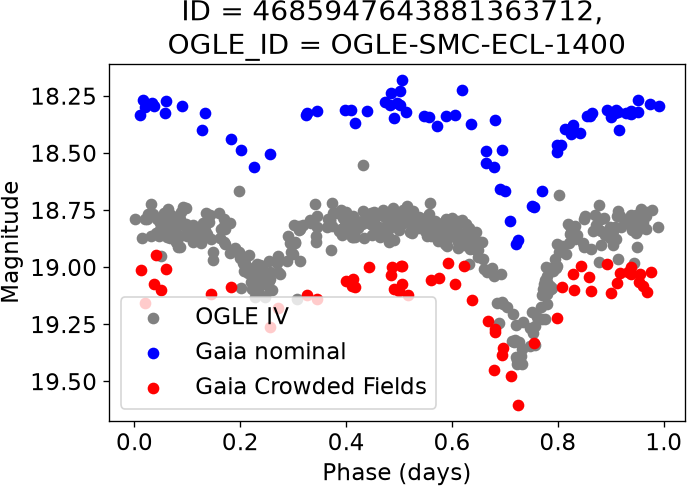}
    \end{center}
	\caption{Examples of light curves for a Cepheid (left), a RR Lyrae star (centre) and an eclipsing binary (right). Vertical offsets were added to the light curves to separate them visually.}
	\label{fig:lightcurve}
\end{figure*}

\subsection{CrowdedFieldEpochAstrometry}
The \texttt{crowded\_field\_epoch\_astrometry} contains individual astrometric measurements for each source in the \texttt{crowded\_field\_source} table (\autoref{sec:dp_CrowdedFieldSource}). It is accessible as DataLink product of the \texttt{crowded\_field\_source} archive table. This data resembles the nominal DR4 epoch astrometry data, the only difference being an additional column that holds the CF image identifier, \texttt{image\_id}, that specifies in which CF image this measurement was done.

In \autoref{fig:epoch_astrometry} we provide three examples of epoch astrometry data. We compare results from both CF astrometry and nominal astrometry -- in both cases, only those points that were used for the astrometric solution are shown. In some cases, the agreement is not as good as in others.

\subsection{CrowdedFieldEpochPhotometry}
The \texttt{crowded\_field\_epoch\_photometry} data product contains individual photometric measurements for each source in the \texttt{crowded\_field\_source} table (\autoref{sec:dp_CrowdedFieldSource}). It is accessible as DataLink product of the \texttt{crowded\_field\_source} \gdr{4} archive table. It resembles the nominal DR4 epoch photometry data without BP/RP-related columns, as there is only $G$-band photometry available for CF sources. In the epoch photometry, the CF \texttt{image\_id} was not included.

In \autoref{fig:lightcurve} we show examples of phase-folded light curves for three variable stars selected from the SMC OGLE catalogue \citep{OGLE4}. We show OGLE, \gaias nominal, and CF light curves, with offsets applied to visually separate them. 

\subsection{CrowdedFieldMOCMap}\label{sec:dp_CrowdedFieldMOCMap}
The CrowdedFieldMOCMaps are International Virtual-Observatory Alliance (IVOA) multi-order coverage (MOC) maps \citep{MOC}.  There are nine CrowdedFieldMOCMaps, one for each CF region. They contain the list of HealPix cell numbers, for which CF data are available. As HealPix level 12 cells are used to create them, their resolution is about 1 arcminute, the same as of the \texttt{crowded\_field\_coverage\_map} (see \autoref{sec:dp_CrowdedFieldCoverageMap}), but unlike the coverage map, the MOC maps provide only the list of the covered cells with no information on the number of scans. They are provided in FITS format directly on the European Space Agency (ESA) Cosmos webpage for auxiliary data.

\subsection{Related data products}
Apart from the specific CF data products, CF data appears in other tables as well.
An overview of the related data products is given in \autoref{tbl:other_tables_summary}.

\begin{table*}
\centering
    \caption{Statistics of CF data appearing in other \gdr{4} tables}
    \begin{tabular}{lrp{7cm}} \hline\hline  \\
    Table & Count & Subset definition  \\ \hline
    \texttt{gaia\_source} & 6,992,553 & new\tablefootmark{a} sources created by the CF pipeline  \\
    \texttt{gaia\_source} & 3,193,725 & nominal sources with astrometry superseded by CF astrometry \\
    \texttt{all\_source\_match} & 12,295,365 & matches between nominal \gaia sources and CF sources \\
    \texttt{crowded\_field\_source\_environment\_match} & 2,297,322 & matches between SEAPipe sources and CF sources \\
    \texttt{crowded\_field\_source\_environment\_match} & 1,171,334 & matches between SEAPipe sources and CF sources, with CF source as winner\\
    \hline
    \end{tabular}
    \label{tbl:other_tables_summary}
    \tablefoot{
    \tablefoottext{a}{new in respect to the nominal \gdr{4} catalogue}
    }
\end{table*}

The main \gdr{4} table \texttt{gaia\_source} contains more than 10 million sources that got their astrometry from the CF pipeline. Almost 7~million sources were new to the main \gaia catalogue, while for further three~million already existing \gaia sources the CF astrometry was regarded to be superior and used to supersede the nominal astrometry. As the full CF catalogue contains 19.7~million sources (see \autoref{tbl:images}), this means that the astrometry of more than half of all sources created by the CF pipeline were propagated into the main \gaia catalogue.

Another two tables, \texttt{all\_source\_match} and \texttt{crowded\_field\_source\_environment\_match}, provide CF source matches in  \autoref{tbl:other_tables_summary} for the numbers. For both match tables, a matching radius of 120\,mas was used.

The \texttt{all\_source\_match} table contains all matches of the nominal DR4 sources that are listed in \texttt{all\_source\_astrometry}. These are matches with CF sources and also with SEAPipe sources. 
In a few cases, several nominal sources were matched to one CF source. It thus happens, that a single CF \texttt{source\_id} is matched to several nominal \texttt{source\_id} in \texttt{all\_source\_match}. In case the CF source astrometry was regarded superior, its astrometry superseded all matched nominal source astrometries in the main DR4 table -- these superseded sources then share the same astrometry and appear as duplicated sources \texttt{gaia\_source}. They will also share the value in \texttt{winning\_source\_id\_astro}, pointing to the CF source. This occurred for about 15,000~sources.

Some sources in \texttt{all\_source\_astrometry} are considered to be of low quality and, thus, they are not included in \texttt{gaia\_source}. CF sources that are matched only to such low-quality nominal sources are then also not included in \texttt{gaia\_source}, even if they have astrometry of a better quality. There are about 110,000 CF sources that are missing in \texttt{gaia\_source} for this reason. Their astrometry and photometry are of course available in the \texttt{crowded\_field\_source} table.

The \texttt{crowded\_field\_source\_environment\_match} table contains matches between CF sources and SEAPipe sources. If a certain source appears in all three catalogues (nominal, SEAPipe, and CF), it should have three matches as well, two of which are listed in \texttt{all\_source\_match} and the last one in \texttt{crowded\_field\_source\_environment\_match}. It is possible, however, that one of the three matches is missing \citep[see Table 9.3 in][]{2026dr4reptE...9M}. In total, there are fewer than 20,000 cases with one out of three links missing. This is not an error, as, for example, the SEAPipe source position and the CF source position can both be within 120 mas from the nominal source, yet they can be separated by more than 120 mas from each other.

As described in \autoref{sec:step:scon}, in a SEAPipe CF match it is also possible that neither the CF source nor the SEAPipe source have a nominal match in \texttt{all\_source\_match}, yet they are matched to each other. If the quality of astrometry was considered good in both cases, both sources appear in \texttt{gaia\_source}, as the promotion to that table was done for CF and SEAPipe sources independently. In that way, two sources with similar astrometric properties appear in the \texttt{gaia\_source} table. We found almost 88,000 such cases.

If a SEAPipe source and a CF source were matched, \texttt{crowded\_field\_source\_environment\_match} states which of the two sources is regarded as superior. In half of the cases, this turned out to be the CF source.

\section{Conclusion}

The \gdr{4} CF source catalogue provides an unprecedented wide-field view of nine selected regions in the sky with extremely high stellar density. This stellar density is problematic or even impossible to handle for the nominal \gaia observing mode.

Along with astrometry and photometry in the CF catalogue, epoch astrometry and epoch photometry are provided for up to 70~individual measurements per source covering a time range of up to 5.5~years. These data can be used for gravitational lens search and stellar variability studies. Additionally, coverage maps and more than 12,000~individual images are provided in FITS format to facilitate further use of these data.

Due to the nature of the SIF CF images used, the CF catalogue is limited to single-band $G$ photometry and it has a lower astrometric quality than the nominal data. However, in the very dense sky regions it was tailored for, it does go about two magnitudes deeper than the main \gdr{4} catalogue.

\begin{acknowledgements} 
This work made use of data from the European Space Agency (ESA) mission \gaia (\url{https://www.cosmos.esa.int/gaia}), processed by the \gaia Data Processing and Analysis Consortium (DPAC, \url{https://www.cosmos.esa.int/web/gaia/dpac/consortium}). Funding for the DPAC has been provided by national institutions, in particular the institutions participating in the \gaia Multilateral Agreement. All of the authors are current or past members of the ESA \gaia mission team and of the \gaia DPAC, and their work has been supported by: the German Aerospace Agency (Deutsches Zentrum für Luft- und Raumfahrt e.V., DLR) through grants 50QG0501, 50QG1401, 50QG2101, 50QG0701, 50QG1101, 50QG1404, 50QG1904, 50QG2604; the Netherlands Research School for Astronomy (NOVA); the Spanish MICIN/AEI/10.13039/501100011033 and by "ERDF A way of making Europe" by the “European Union” through grant PID2021-122842OB-C21 and PID2024-157964OB-C21, and the Institute of Cosmos Sciences University of Barcelona (ICCUB, Unidad de Excelencia ’Mar\'{\i}a de Maeztu’) through grant CEX2024-001451-M and the project 2021-SGR-00679 GRC de l'Agència de Gestió d'Ajuts Universitaris i de Recerca (Generalitat de Catalunya). \\

This work was supported by activities carried out under a programme of, and funded by, the European Space Agency (EXPRO 4000132226 and PRODEX 4000145062); the Swedish National Space Agency (SNSA/Rymdstyrelsen); the United Kingdom Particle Physics and Astronomy Research Council (PPARC), the United Kingdom Science and Technology Facilities Council (STFC), and the United Kingdom Space Agency (UKSA) through the following grants: PP/D006503/1, PP/D006511/1, PP/D006546/1, PP/D006570/1, PP/D006791/1, ST/I000852/1, ST/J005045/1, ST/K00056X/1, ST/K000209/1, ST/K000756/1, ST/K000578/1, ST/L002388/1, ST/L006553/1, ST/L006561/1, ST/N000595/1, ST/N000641/1, ST/N000978/1, ST/N001117/1, ST/S000089/1, ST/S000976/1, ST/S000984/1, ST/S001123/1, ST/S001948/1, ST/S001980/1, ST/S002103/1, ST/V000969/1, ST/W002469/1, ST/W002493/1, ST/W002671/1, ST/W002809/1, EP/V520342/1, ST/X00158X/1, ST/X001601/1, ST/X001636/1, ST/X001687/1, ST/X002667/1, ST/X002683/1, ST/X002969/1 and UKRI9452:APP68395.\\

The authors thankfully acknowledge the computer resources from MareNostrum, and the technical expertise and assistance provided by the Red Espa\~{n}ola de Supercomputaci\'{o}n at the Barcelona Supercomputing Center - Centro Nacional de Supercomputaci\'{o}n (AECT-2021-1-0013, AECT-2021-2-0008, AECT-2021-3-0006, AECT-2022-1-0009, AECT-2022-2-0009, AECT-2022-3-0012, AECT-2023-1-0005).\\

This work used IRIS computing resources funded by the Science and Technology Facilities Council (UK).\\

It utilises observations made with the NASA/ESA Hubble Space Telescope, obtained from the data archive at the Space Telescope Science Institute (STScI). STScI is operated by the Association of Universities for Research in Astronomy, Inc. under NASA contract NAS 5-26555.
This paper also makes use of data from the Optical Gravitational Lensing Experiment (OGLE).\\

The Crowded Field data processing has made use of: astropy, a community-developed core Python package for Astronomy \citep{2018AJ....156..123A, 2013A&A...558A..33A}; astroquery \citep{2019AJ....157...98G}; matplotlib, a Python library for publication quality graphics \citep{Hunter:2007}; numpy \citep{harris2020array}; pandas \citep{McKinney_2011}; \href{http://www.starlink.ac.uk/topcat/}{TOPCAT}, an interactive graphical viewer and editor for tabular data \citep{2005ASPC..347...29T}; scipy \citep{Virtanen_2020}.

\end{acknowledgements}

%

\bibliographystyle{aa} 
\bibliography{references_ours}

\begin{appendix}
\section{Photometric corrections for external catalogues}\label{sec:hsc_calibration}

To use the external catalogues for validation, we needed to estimate \gaia $G$-band magnitudes of sources in  these catalogues. Here, we describe the procedure for the Hubble Source Catalogue (HSC). Procedures for all other catalogues follow the same strategy.
We obtained HSC data using the MAST Casjobs interface\footnote{\url{https://mastweb.stsci.edu/mcasjobs/default.aspx}}. The result was filtered: for every possible HSC colour we calculated a three-sigma range using sources for which the colour was available, and all sources with a given colour outside of the three-sigma range were removed from the sample as outliers.

We then built a training set by matching CF sources to HSC sources using a simple positional match with a generous 250~mas matching radius. The training set then contained sources with both HSC measurements and \gaia $G$-band magnitude from the CF source ($G_{real}$). 
Each source in HSC has measurements in one or several magnitude bands. 
We used all bands and possible colours available for a given source, applying two corrections to them.
The first correction was calculated from the median magnitude difference between each HSC band and the $G$-band. Then for every possible colour built from two HSC magnitudes $A$ and $B$, a colour-correction was applied using a linear fit to $G-A$ and $G-B$ colours as a function of the $A-B$ colour. The final estimate of the predicted magnitude $G_{pred}$ was obtained as a mean of the corrected magnitudes in all available bands.

The uncertainties in $G_{pred}$ were estimated using the known differences between $G_{pred}$ and $G_{real}$ in the training set. We estimated the uncertainty as $1/3$ of the maximum difference of $G_{pred} - G_{real}$ as a function of $G_{pred}$. This was done separately for all sources having one, two or more magnitudes in the HSC catalogue.

\section{Known issues} \label{sec:issues}

Nothing is perfect -- and this holds for the CF catalogue as well. Some of the issues in the CF catalogue were known early on, but it was not possible to incorporate them into catalogues on time for DR4. They will be addressed in the future catalogue release.
In \cite{2026dr4reptE...9M} a detailed list of known issues is provided for the CF data. Here, only the most important ones are highlighted.

\subsection{Missing bright sources}

In total, there are 483~sources brighter than 16th~magnitude in the \texttt{gaia\_source} archive table that are missing in the \texttt{crowded\_field\_source} table. There are several reasons for this:

A very bright star, namely, a $\gamma$ Sgr with $G=2.72$, is located in one of the CF regions. Not only is it too bright to be properly processed by the CF pipeline, but it also contaminates its environment so much that all sources within 20" around it had to be removed from the CF catalogue, we refer to \autoref{sec:step:ipd}. 

\begin{table}
    \centering
    \caption{Bright sources missing in the CF catalogue}
    \footnotesize
 	\begin{tabular}{lrrrl}
       \hline \hline
	 	\texttt{source\_id}   & $\mu_{\alpha *}$ & $\mu_{\delta}$ & G & Region\\ 
        \hline
		4049975081571729920&$-$48.83 & $-$204.86&  2.72 & Baade's win.\\
		4050309195613114624& &  & 4.45 & Baade's win.\\
		5842015070082092416& 40.22 &   $-$5.84 &  5.59 & NGC\,4372           \\
		6083665632579264640&$-$51.04 &  $-$21.93 &  6.50 & NGC\,5139           \\
		5842473841306561408&$-$40.57 &  $-$10.37 &  6.60 & NGC\,4372           \\
		5841638865309334912& $-$7.21 &   $-$8.36 &  6.61 & NGC\,4372           \\
		6083818876983656576&$-$27.40 &  $-$20.91 &  6.92 & NGC\,5139           \\
		4658217939016401920&  4.25 &  $-$28.93 &  6.97 & LMC               \\
		5841643503871160576&$-$39.52 &  $-$10.87 &  7.03 & NGC\,4372           \\
		4050204707712622336& $-$3.61 &  $-$16.62 &  7.07 & Baade's win.\\
		4077591446390686976& $-$7.18 &   $-$8.11 &  7.13 & NGC\,6656           \\ 
		\hline
	\end{tabular}
    \label{tbl:missing_bright}
    \tablefoot{SourceId 4049975081571729920 is also known as $\gamma$ Sgr.}
\end{table}

There are ten further bright sources with $G < 7.2$ that are too bright to be properly detected in CF images. Due to the relatively large exposure time of the SIF CF images, they saturate too many samples in the image to get a reliable detection. These stars are listed in \autoref{tbl:missing_bright}.
As a side-effect, a proper scene cannot be built in the vicinity of these stars, hence astrometry and photometry of other close-by sources are also affected. 

One hundred missing stars have `technical' reasons for being missed: These are limitations in the CF pipeline, such as the inability to group detections of high proper-motion objects; the inability to resolve close-by bright sources; or minor processing issues. Interested readers can find more details in the `known issues' section of \cite{2026dr4reptE...9M}. 

For the remaining 372~sources a visual inspection suggests, that they are likely problematic in the nominal data and their non-appearance in the CF catalogue might be correct: they seem to be either spurious or blends of two or more sources. And indeed, they are flagged to have unreliable astrometry in the nominal \gdr{4} catalogue. So in fact it is good that the CF catalogue does not contain them.

\subsection{Missing matches to nominal catalogue}
Some CF sources, especially in the outer parts of the CF regions, have a very low number of observations that is close to the limit and just above ten. As a consequence, the accuracy of their astrometric solutions is lower than average and their positional uncertainties can even get larger than 100\,mas in a certain direction. Therefore, when CF sources are matched to the nominal catalogue \texttt{all\_source\_astrometry} with a 120\,mas matching radius, some genuine matches are missed due to the large positional offset. CF sources that have only two-parameter solutions and positional uncertainties above 100\,mas should thus be used with care.

\subsection{Incorrect matches}
There are some wrong matches between nominal DR4 sources and CF DR4 sources in \texttt{all\_source\_match}, that are due to a bug in the matching procedure. This bug introduced an offset equal to the source's parallax to the nominal source positions. 
This resulted in some incorrect matches -- meaning that sources further apart than 120\,mas were matched -- and some missing matches -- where sources closer than 120\,mas were not matched. In total there are roughly 3,000~CF sources affected.

\subsection{Negative AC positions}
For a small fraction of detections, the across-scan (AC) position predicted by AGIS is anomalously negative: Approximately 40,000~CF sources got predicted AC values between -13,000 and -600\,mas, which obviously is incorrect. 
This issue does not seem to degrade the astrometric accuracy of the affected sources though.

\subsection{Epoch photometry flag}
The flag \texttt{has\_epoch\_photometry} is wrongly set to false for all sources in \texttt{crowded\_field\_source}. It states that there is no epoch photometry, though actually epoch photometry does exist for all sources in the CF catalogue.

\section{Parallax and proper motion biases}\label{sec:appendix_bias}
CF observations were done exclusively with \gaia's Sky Mapper CCDs, while nominal observations use the Astrometric Field CCDs AF1 - AF9. Hence, even if calibrations for SM and AF are related, there is still some systematic differences, or biases, between CF and nominal astrometric results. 

We observe linear relations between nominal and CF $G$ magnitudes and systematic differences between nominal and CF astrometric parameters. These relations vary from region to region. In \autoref{tbl:astrometric_bias} we provide the coefficients of these linear relations for each region and each astrometric parameter. 
In some regions there are some small-scale spatial systematics, but on levels much smaller than the $G$ dependence: around 0.2 mas for positions and parallaxes and 0.15 \masyr for proper motions.

These corrections are not to be confused with the parallax bias of the main astrometric solution \citep[see][]{DR4-DPACP-207}, therefore for correct parallaxes both corrections should be applied in the correct order.

\begin{table}[b!]
\caption{Correction coefficients for systematic biases}
\begin{tabular}{p{1.6cm}p{1.1cm}rr}
\hline \hline  
Region & Parameter & \multicolumn{1}{c}{$a$} & \multicolumn{1}{c}{$b$} \\
\hline
BAADE\_S & $\alpha$ & $0.034\pm0.013$ & $1.031\pm0.215$ \\
\_WINDOW& $\delta$ & $0.080\pm0.006$ & $-0.514\pm0.107$ \\
& $\varpi$ & $-0.123\pm0.005$ & $0.875\pm0.086$ \\
& $\mu_{\alpha *}$ & $-0.031\pm0.006$ & $0.267\pm0.097$ \\
& $\mu_{\delta}$ & $-0.102\pm0.005$ & $1.437\pm0.082$ \\
\hline
\multirow{5}{*}{LMC} & $\alpha$ & $0.060\pm0.005$ & $-1.216\pm0.092$ \\
& $\delta$ & $-0.120\pm0.005$ & $1.730\pm0.083$ \\
& $\varpi$ & $-0.072\pm0.001$ & $0.634\pm0.020$ \\
& $\mu_{\alpha *}$ & $0.036\pm0.001$ & $-0.473\pm0.019$ \\
& $\mu_{\delta}$ & $0.088\pm0.003$ & $-1.601\pm0.051$ \\
\hline
\multirow{5}{*}{NGC\,104} & $\alpha$ & $-0.248\pm0.008$ & $4.332\pm0.135$ \\
& $\delta$ & $-0.024\pm0.003$ & $0.367\pm0.047$ \\
& $\varpi$ & $-0.062\pm0.002$ & $0.489\pm0.028$ \\
& $\mu_{\alpha *}$ & $0.095\pm0.001$ & $-1.555\pm0.022$ \\
& $\mu_{\delta}$ & $-0.023\pm0.002$ & $0.240\pm0.026$ \\
\hline
\multirow{5}{*}{NGC\,4372} & $\alpha$ & $0.322\pm0.008$ & $-3.845\pm0.137$ \\
& $\delta$ & $0.065\pm0.002$ & $-0.526\pm0.026$ \\
& $\varpi$ & $-0.074\pm0.001$ & $0.979\pm0.024$ \\
& $\mu_{\alpha *}$ & $-0.073\pm0.001$ & $1.094\pm0.021$ \\
& $\mu_{\delta}$ & $0.011\pm0.002$ & $-0.506\pm0.030$ \\
\hline
\multirow{5}{*}{NGC\,5139} & $\alpha$ & $0.097\pm0.008$ & $-0.240\pm0.136$ \\
& $\delta$ & $0.096\pm0.002$ & $-2.339\pm0.035$ \\
& $\varpi$ & $-0.049\pm0.004$ & $0.473\pm0.061$ \\
& $\mu_{\alpha *}$ & $-0.097\pm0.002$ & $1.093\pm0.024$ \\
& $\mu_{\delta}$ & $-0.038\pm0.001$ & $0.453\pm0.014$ \\
\hline
\multirow{5}{*}{NGC\,6121} & $\alpha$ & $0.122\pm0.018$ & $-0.443\pm0.296$ \\
& $\delta$ & $0.123\pm0.003$ & $-1.567\pm0.052$ \\
& $\varpi$ & $-0.139\pm0.006$ & $1.708\pm0.109$ \\
& $\mu_{\alpha *}$ & $-0.107\pm0.010$ & $0.977\pm0.173$ \\
& $\mu_{\delta}$ & $-0.110\pm0.004$ & $1.371\pm0.070$ \\
\hline
\multirow{5}{*}{NGC\,6656} & $\alpha$ & $0.075\pm0.011$ & $-0.007\pm0.192$ \\
& $\delta$ & $0.157\pm0.007$ & $-1.703\pm0.113$ \\
& $\varpi$ & $-0.128\pm0.007$ & $1.237\pm0.115$ \\
& $\mu_{\alpha *}$ & $-0.067\pm0.006$ & $1.269\pm0.093$ \\
& $\mu_{\delta}$ & $-0.130\pm0.005$ & $1.844\pm0.079$ \\
\hline
\multirow{5}{*}{SGR\_I} & $\alpha$ & $0.211\pm0.016$ & $-1.775\pm0.268$ \\
& $\delta$ & $0.175\pm0.009$ & $-2.067\pm0.156$ \\
& $\varpi$ & $-0.191\pm0.009$ & $1.718\pm0.143$ \\
& $\mu_{\alpha *}$ & $-0.096\pm0.005$ & $1.135\pm0.086$ \\
& $\mu_{\delta}$ & $-0.140\pm0.006$ & $1.963\pm0.101$ \\
\hline
\multirow{5}{*}{SMC} & $\alpha$ & $-0.291\pm0.005$ & $5.066\pm0.077$ \\
& $\delta$ & $-0.045\pm0.001$ & $0.702\pm0.024$ \\
& $\varpi$ & $-0.069\pm0.002$ & $0.696\pm0.029$ \\
& $\mu_{\alpha *}$ & $0.099\pm0.001$ & $-1.609\pm0.022$ \\
& $\mu_{\delta}$ & $-0.009\pm0.001$ & $0.171\pm0.023$ \\
		\hline
\end{tabular}
\tablefoot{Coefficients for the correction of the systematic bias between nominal and CF astrometric parameters for all CF regions with $V_{nominal} = V_{crowded\_field} + a * G + b$ . Units are mas for $\alpha$, $\delta$ and $\varpi$ and  \masyr for $\mu_{\alpha *}$ and $\mu_{\delta}$}
\label{tbl:astrometric_bias}
\end{table}

\begin{figure*}
    \centering
    \includegraphics[width=0.86\linewidth]{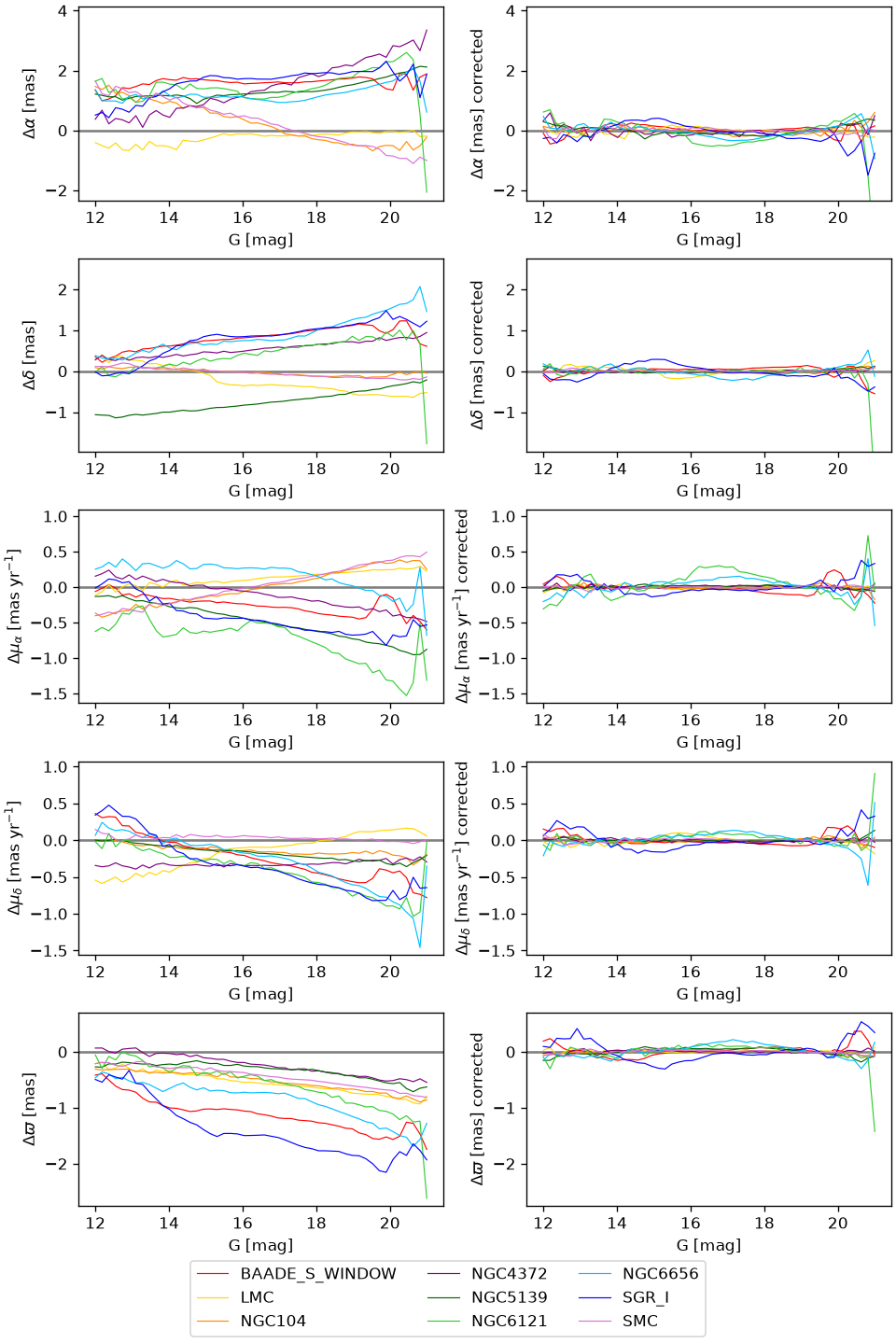}
    \caption{Astrometric bias before (left) and after (right) applying the bias correction presented in \autoref{tbl:astrometric_bias}.}
    \label{fig:astrometric_bias}
\end{figure*}

In \autoref{fig:astrometric_bias} we show astrometric biases before and after the correction was applied. Some residuals, especially at bright and faint ends can still be seen, but on a level that is much smaller or comparable to typical astrometric uncertainties in CF sources, we refer to \autoref{fig:uncertainty}.
\section{Proper motion distributions}\label{sec:appendix_pm}

\begin{figure*}
    \centering
    \includegraphics[width=0.45\linewidth]{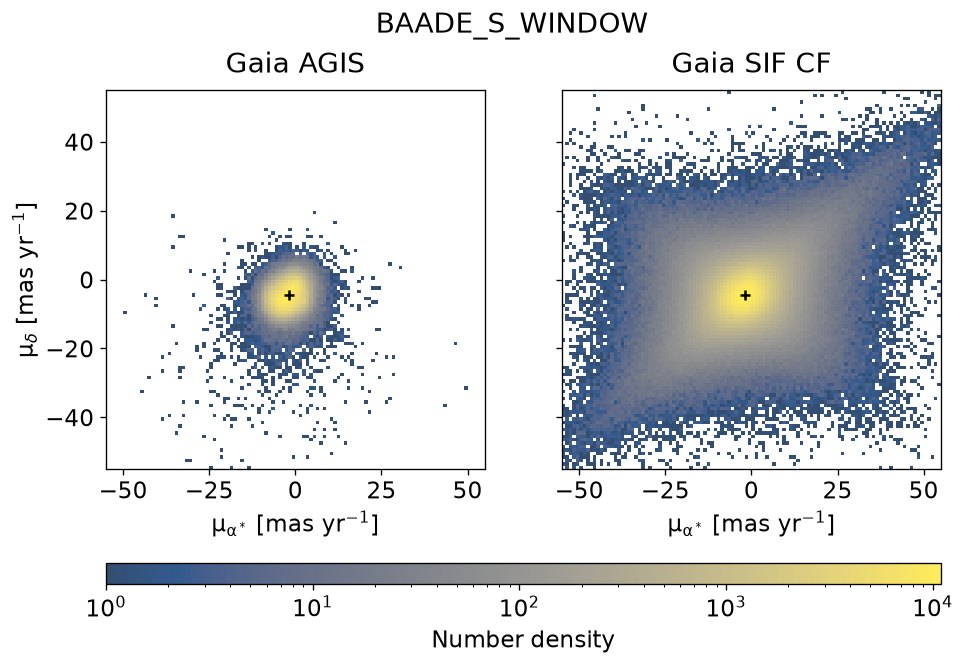}
    \includegraphics[width=0.45\linewidth]{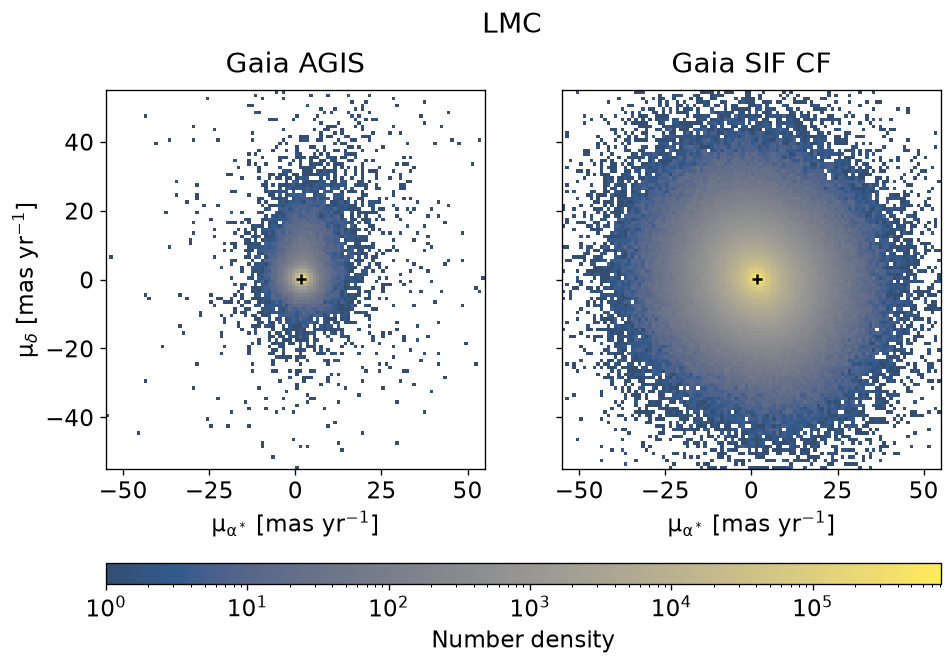}

    \includegraphics[width=0.45\linewidth]{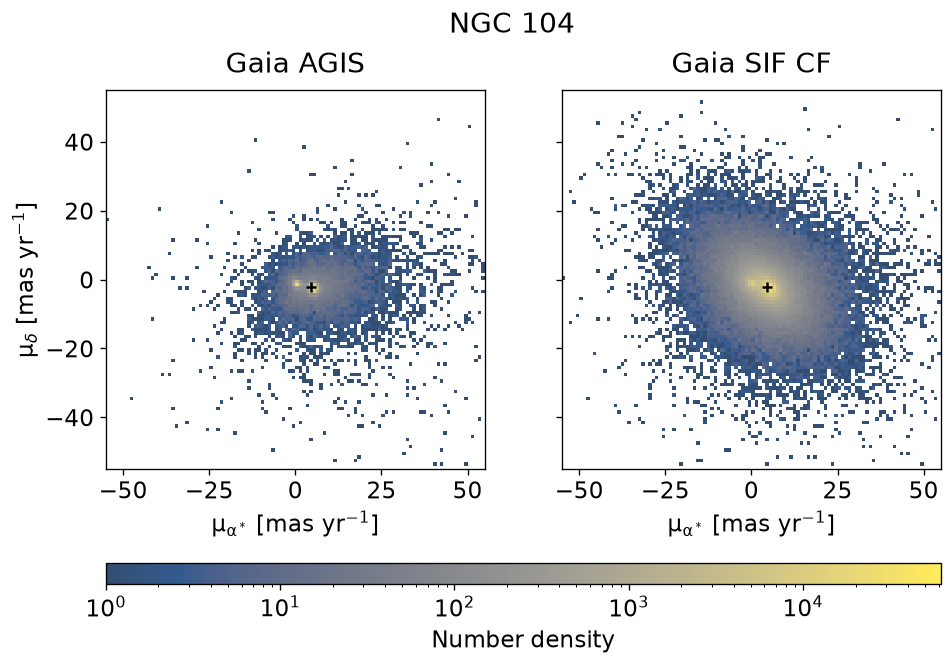} 
    \includegraphics[width=0.45\linewidth]{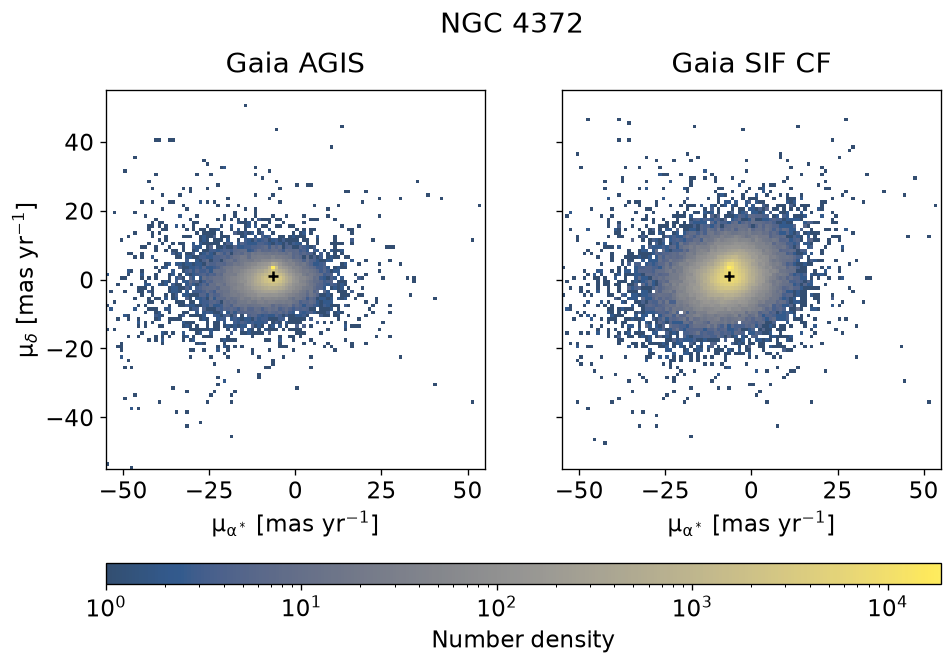}

    \includegraphics[width=0.45\linewidth]{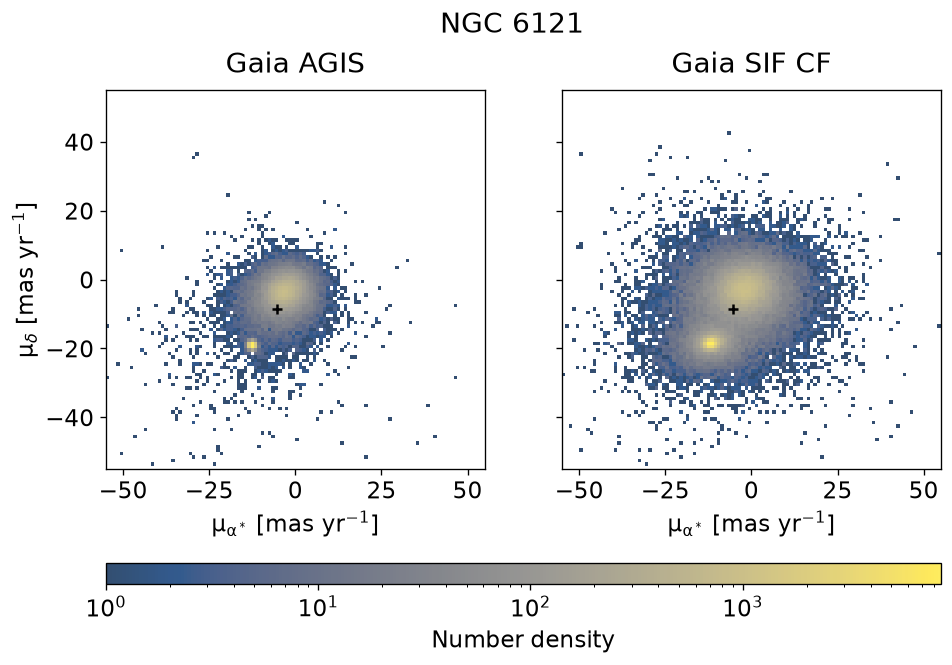} 
    \includegraphics[width=0.45\linewidth]{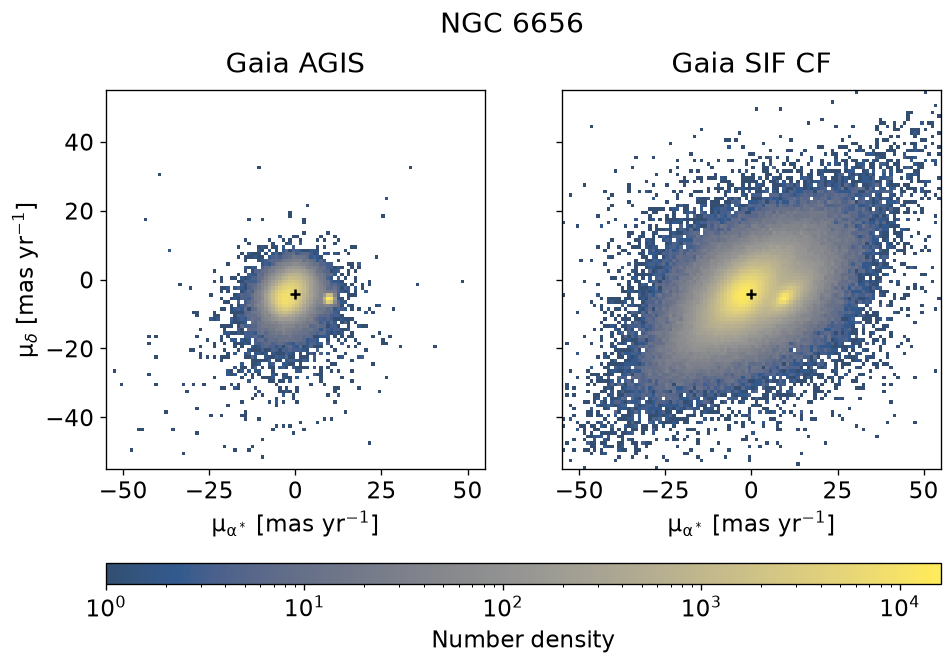}

    \includegraphics[width=0.45\linewidth]{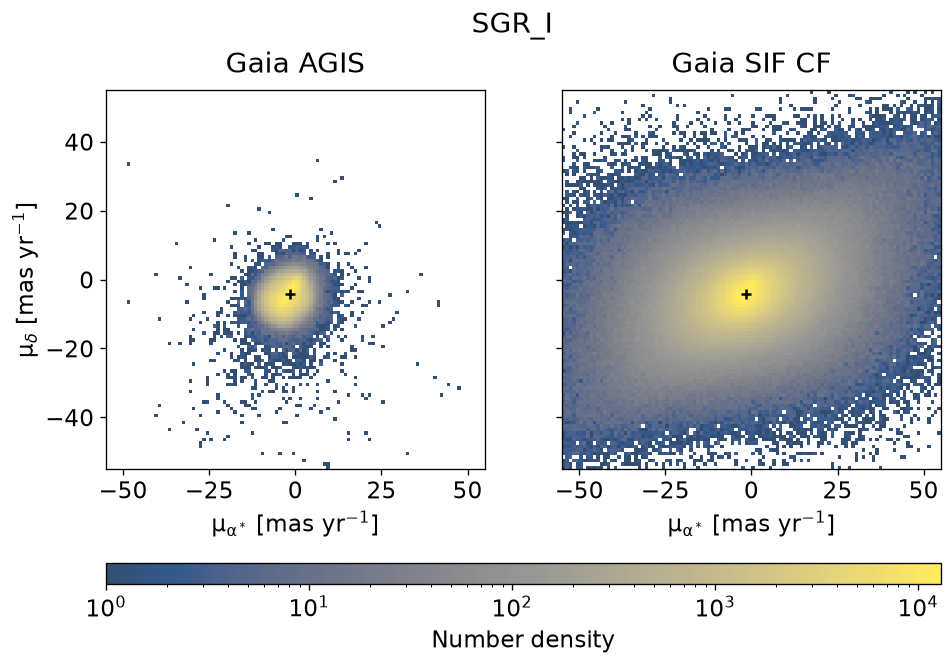}
    \includegraphics[width=0.45\linewidth]{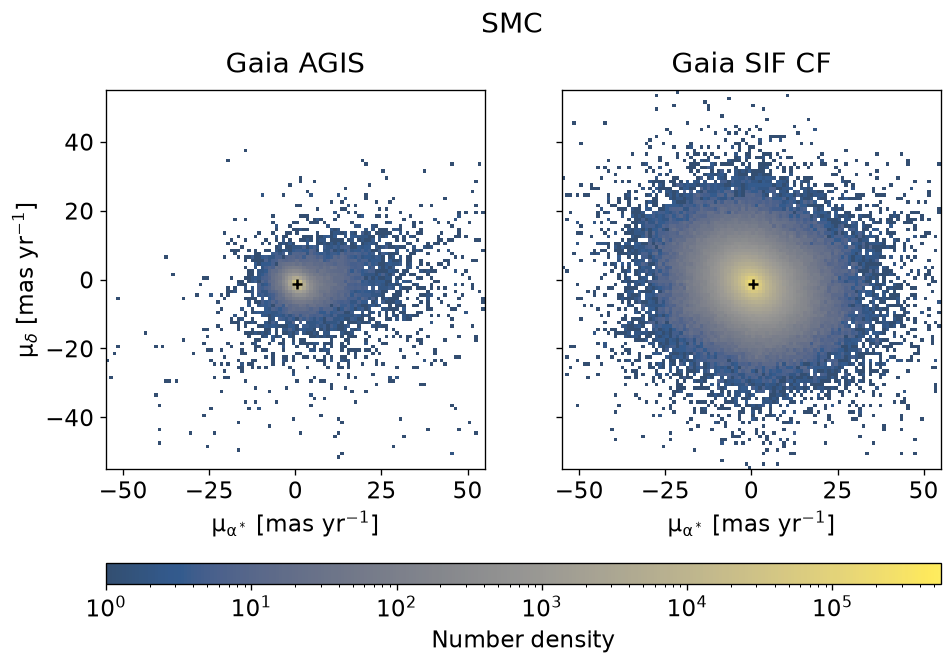} 
    \caption{Same as \autoref{fig:pm_ngc5139}, but for the other eight CF regions.}
    \label{fig:pm_all}
\end{figure*}

In \autoref{fig:pm_ngc5139} we show a proper motion distribution comparison for NGC\,5139. Here, in \autoref{fig:pm_all}, a similar comparison is given for the remaining eight regions. In all cases, X-shaped distributions in the CF data are caused by objects with large proper motion uncertainties and high correlations between proper motions in right ascension and declination.

\section{\gaia archive query}\label{sec:query}

Below, we give an example showing how to retrieve all reliable \gaia CF sources within 0.8 degree radius around $\omega$ Cen cluster centre from the \gdr{4} archive via Astronomical Data Query Language (ADQL):

\noindent
\begin{verbatim}
SELECT source_id, ref_epoch, ra, ra_error, dec, 
dec_error, pmra, pmra_error, pmdec, pmdec_error, 
phot_g_mean_mag, l, b, n_scans
FROM gaiadr4.crowded_field_source
WHERE
1=CONTAINS(POINT('ICRS', ra, dec), 
CIRCLE('ICRS', 
201.69399972775088, -47.484610741298994, 0.8))
AND astrometric_duplicate_source_id is null
AND is_spurious = 'False'
\end{verbatim}

The last two clauses in the query remove sources flagged as duplicates or spurious.

\newpage
\section{List of acronyms}

A list of acronyms used in this paper is presented in \autoref{tab:acronyms}.
\begin{table}[htbp]
    \caption{Acronyms throughout this paper}\label{tab:acronyms}    
    \centering    
    \begin{tabular}{ p{2cm} p{6cm}}
    \hline\hline 
    \textbf{Acronym} & \textbf{Description}  \\
    \hline
    AC & Across scan direction \\ 
    ADQL & Astronomical Data Query Language \\
    AF & Astrometric Field \\ 
    AGIS & Astrometric Global Iterative Solution \\ 
    AL & Along scan direction \\ 
    CCD & Charge-Coupled Device \\ 
    CF & Crowded Field \\ 
    DPAC & Data Processing and Analysis Consortium \\ 
    DR3 & Data Release 3 \\ 
    DR4 & Data Release 4 \\  
    ESA & European Space Agency \\ 
    FPR & Focused Product Release \\ 
    HDU & Header and data unit \\
    HST & Hubble Space Telescope \\ 
    IDU & Intermediate Data Update \\     
    IPD & Image Parameter Determination \\
    IVOA & International Virtual-Observatory Alliance \\
    LMC & Large Magellanic cloud \\ 
    MOC & Multi-order Coverage (map) \\
    NGC & New General Catalogue \\ 
    PSF & Point Spread Function \\ 
    SIF & Service Interface Function \\ 
    SM & Sky Mapper \\ 
    SMC & Small Magellanic cloud \\ 
    WCS & World Coordinate System \\
    \end{tabular}
\end{table}

\end{appendix}

\end{document}